\documentclass{aa}  

\usepackage{graphicx}
\usepackage{txfonts}
\usepackage{bbm}
\usepackage{bm}
\usepackage{url}
\usepackage{natbib}
\usepackage{amsmath}
\usepackage[breaklinks=true]{hyperref} 
\hypersetup{colorlinks=true,urlcolor=blue,citecolor=blue,pdfborder= 0 0 0}
\bibpunct{(}{)}{;}{a}{}{,}    
\usepackage{xcolor}

\def\code#1{\texttt{#1}}

\begin{document}

   \title{Wide Area VISTA Extragalactic Survey (WAVES): photometric redshift catalogue and target selection for spectroscopy}
   \titlerunning{WAVES photometric redshifts}

   \author{L.~E.~Suelves\inst{1}
        \and
        G.~Kaur\inst{2}
        \and
        I.~Baldry\inst{3}
        \and
        S.~Bellstedt\inst{4}
        \and
        M.~Bilicki\inst{2}
        \and
        B.~Deshev\inst{1}
        \and
        S.~P.~Driver\inst{4}
        \and
        K.~J.~Duncan\inst{5}
        \and
        W.~A.~Hellwing\inst{2}
        \and
        M. Jarvis\inst{6,7}
        \and
        Z.~R.~Jones\inst{1}
        \and
        J.~Laur\inst{1}
        \and
        J.~Loveday\inst{8}
        \and
        D.~Pandey\inst{1}
        \and
        S.~Philipsborn\inst{8}
        \and
        A.~S.~G.~Robotham\inst{4}
        \and
        E.~N.~Taylor\inst{9}
        \and
        L.~Tortorelli\inst{10}
        \and
        T.~Tuvikene\inst{1}
        \and
        E.~Tempel\inst{1,11}
          }

   \institute{Tartu Observatory, University of Tartu, Observatooriumi 1, 61602 Tõravere, Estonia\\
            \email{suelves@ut.ee, elmo.tempel@ut.ee}
            \and 
            Center for Theoretical Physics, Polish Academy of Sciences, al. Lotników 32/46, 02-668 Warsaw, Poland
            \and 
            Astrophysics Research Institute, Liverpool John Moores University, IC2, Liverpool Science Park, 146 Brownlow Hill, Liverpool, L3 5RF, UK
            \and 
            International Centre for Radio Astronomy Research (ICRAR), M468, University of Western Australia, Crawley, WA 6009, Australia
            \and 
            Institute for Astronomy, University of Edinburgh, Edinburgh EH9 3HJ, UK
            \and  
            Astrophysics, Department of Physics, University of Oxford, Keble Road, Oxford OX1 3RH, UK
            \and  
            Department of Physics and Astronomy, University of the Western Cape, Robert Sobukwe Road, Bellville 7535, Cape Town, South Africa
            \and  
            Astronomy Centre, University of Sussex, Falmer, Brighton BN1 9QH, UK
            \and  
            Centre for Astrophysics and Supercomputing, Swinburne University of Technology, Mail Number H29, PO Box 218, Hawthorn, VIC 3122, Australia
            \and  
            Universit\"ats-Sternwarte M\"unchen, Universit\"at M\"unchen, Scheinerstr. 1, 81679 M\"unchen, Germany
            \and  
            Estonian Academy of Sciences, Kohtu 6, 10130 Tallinn, Estonia
            }



  \abstract
  {}
   {The 4MOST WAVES survey will obtain a detailed and highly complete view of the Cosmic Web by delivering $\sim$2M galaxy spectra. The galaxies to be observed have to be pre-selected from a target catalogue. We produce the photometric redshift catalogue for WAVES and outline how the photometric redshifts were used for WAVES target selection.}
   {Based on the WAVES $ugriZYJHK_s$ photometry, we derived photometric redshifts using four different methods: Scaled Flux Matching (SFM), Gaussian Processes (GPz), template fitting (TOPz) and Machine Learning based on XGBoost. We combined the output posteriors of these methods using logarithmic pooling.}
   {We validate the photometric redshift (photo-$z$) measurements through DESI DR1 spectroscopic redshifts (spec-$z$s) within the WAVES magnitude limits. We show how the photo-$z$s have comparable quality in calibration/training and validation, and determine the combined method to be the most adequate for the target selection due to its lowest outlier fraction and scatter relative to the spec-$z$s. We describe the quality of the target selection in the validation data, obtaining a completeness of more than 98\% in the Wide and Deep survey regions. The combination of photometric redshift posteriors allows the mitigation of systematic biases in individual methods and produces more accurate photometric redshift estimates than each individual method. Finally, we provide the combined photo-$z$ catalogue in the form of a Quality Controlled WAVES Released Information Pack (RIP).}  
   {}


   \maketitle
%

\section{Introduction}

Extragalactic astrophysics is fundamentally influenced by the redshift effect of the cosmological expansion. The emitted spectral energy distribution (SED) of galaxies shifts and stretches in wavelength, so that an estimation of the redshift is required to reliably interpret galactic flux measurements in terms of physical processes. It can also be used as a proxy of galactic distances, both relative to us or to other galaxies, even though it is influenced by other velocity components related to the dynamics within local cosmic flows. In fact, the description of the large-scale structure of the Universe relies strongly on redshift to add depth to our otherwise two-dimensional view. Nonetheless, accurate redshift estimates require spectroscopic observations that are limited in comparison to photometric imaging. Thus, photometric redshifts derived from broad-band flux measurements provide an efficient but less reliable result in the absence of spectra.

The Wide Area VISTA Extragalactic Survey \citep[WAVES;][]{2019Msngr.175...46D} will be one of the scientific surveys carried out with the 4-metre Multi-Object Spectroscopic Telescope \citep[4MOST;][]{2019Msngr.175....3D, 2019Msngr.175...12W}. Focused on obtaining a dense spectroscopic dataset of galaxies, WAVES will lead to a detailed study of the Cosmic Web structure and galaxy evolution, only possible thanks to the unprecedentedly high fibre density and efficient fibre-to-target assignment algorithm \citep{2020A&A...635A.101T, 2020MNRAS.497.4626T} of the 4MOST instrument. WAVES is designed to create a complete sample of galaxies in two depth regimes: out to redshift $z$ = 0.2 for WAVES-Wide (WW), and out to redshift $z$ = 0.8 for WAVES-Deep (WD) covering the GAMA G23 field (WD23) and the Deep Drill Field (DDF) regions (WD01, WD02, WD03, and WD10).

The WAVES sources require preselection in order to build the target catalogue that will be spectroscopically observed with 4MOST. This presents the challenge of creating a complete galaxy sample with a redshift limit before this redshift can actually be measured. Photometric redshift measurements (photo-$z$) can provide a proxy of the spectroscopic redshift (spec-$z$) that can be used for generating the target catalogue. 
Most of WAVES sources will be selected through Very Large Telescope (VLT) Survey Telescope \citep[VST;][]{2005Msngr.120...10C} and Visible and Infrared Survey Telescope for Astronomy \citep[VISTA;][]{2015A&A...575A..25S} observations, as described in \cite{bellstedt2026wideareavistaextragalactic}.
They will have a photometric limit in the $Z$-band apparent magnitude of $m_Z < 21.1$ for WW and $m_Z < 21.25$ for WD. WW will cover the $\sim 1\,200$ square degrees of the Kilo-Degree Survey \citep[KiDS;][]{2013ExA....35...25D} and the VISTA Kilo-degree Infrared Galaxy survey \citep[VIKING;][]{2013Msngr.154...32E}, specifically the KiDS-North and KiDS-South fields, corresponding to WW North (WWN) and WW South (WWS) respectively. WD will cover $\sim$ 65 square degrees corresponding to the Galaxy And Mass Assembly \citep[GAMA;][]{2022MNRAS.513..439D} G23 field, and the DDFs will cover four hexagonal regions of 4 square degrees each (the size of one 4MOST pointing) corresponding to the ELAIS-S, XMMLSS, ECDFS, and COSMOS regions.

The photometric measurements of a galaxy provide the flux in an electromagnetic pass-band that includes a wide window in wavelength. While a spec-$z$ measurement relies on identifying known absorption or emission lines or spectral breaks and calculating the wavelength shift \citep{1995ASPC...77..496M}, or on cross-correlating the spectroscopic observations with template spectra \citep{1979AJ.....84.1511T, 1992ASPC...25..432K, 2014MNRAS.441.2440B}, among other techniques \citep[e.g.,][]{1998ApJ...492...98G}, a photo-$z$ estimate obtains this shift from the shape of the SED that is measured at very low spectral resolution. This has two main implications: 1) photo-$z$ measurements rely strongly on using known spec-$z$s for training, calibration, or quality assessment, and 2) photo-$z$s have larger error bars than spec-$z$ due to said lower spectral resolution. Degeneracies in colour space or the lack of relevant photometric bands covering key spectral features for some redshift ranges also contribute to the lower accuracy of photo-$z$ measurements. The techniques for estimating photo-$z$ can be separated into two classes: template fitting or empirical methods, which include photometric matching or machine learning models.


Template-fitting techniques involve fitting the observed fluxes to SED templates from observed and/or synthetic spectra, providing estimates of the physical parameters of the galaxy. Some examples are EAZY \citep{2008ApJ...686.1503B}, LePhare \citep{1999MNRAS.310..540A, 2006A&A...457..841I}, HyperZ \citep{2000A&A...363..476B}, and TOPz \citep{2022A&A...668A...8L, 2025A&A...703A.261T}.

The machine learning field offers a wide variety of methodologies that can learn to connect photometric properties with redshifts using spectroscopic measurements for training. These include, among others, fully connected neural networks \citep{2004PASP..116..345C, 2016PASP..128j4502S, 2018A&A...616A..69B, 2025JCAP...01..097P}, perceptron-based networks  \citep{2021MNRAS.507.5034R}, convolutional neural networks \citep{2018A&A...609A.111D, 2019A&A...621A..26P, 2021A&A...651A..55S, 2024MNRAS.527..651T}, Bayesian neural networks \citep{2024ApJ...964..130J}, decision trees \citep{2010ApJ...715..823G, 2013MNRAS.432.1483C, 2016PASP..128j4502S}, Gaussian processes \citep{2016MNRAS.455.2387A, 2016MNRAS.462..726A, 2020MNRAS.498.5498H, 2022MNRAS.512.3662D}, genetic algorithms \citep{10.1093/mnras/stv430}, self-organising maps \citep{2014MNRAS.438.3409C, 2020ApJ...888...83W}, and nearest neighbour approaches \citep{2018PASJ...70S...9T, 2026A&A...711A...5E}, with some works using combinations of these and other approaches. Empirical photometric matching models quantify the close similarity between photometric and spectroscopic sources in multidimensional spaces of fluxes and/or colours \citep{2007MNRAS.380.1608L, 2016MNRAS.460.1371B, 2021MNRAS.500.1557B}.


Bayesian inference \citep{laplace1986memoir} is useful for photo-$z$ modelling as it allows for the construction of a probability density distribution (PDF) over the redshift. The Bayesian approach makes it possible to include physically motivated priors such as luminosity or mass distribution functions \citep[e.g.][]{2025A&A...703A.261T} or to combine multiple photo-$z$ PDFs in order to extract a more precise photo-$z$ estimate \citep{2013ApJ...775...93D, 2014MNRAS.442.3380C, 2021A&A...648A...4D, 2023ApJ...942...36K, 2025arXiv251103802D}. The latter constitutes the methodological core of this work: the combination through logarithmic pooling of the four photo-$z$ methods. These methods are Tartu Observatory Photometric redshift  \citep[TOPz;][]{2022A&A...668A...8L, 2025A&A...703A.261T}, Scaled Flux Matching \citep[SFM;][]{2021MNRAS.500.1557B}, Gaussian Process photo-$z$ \citep[GPz;][]{2022MNRAS.512.3662D}, and the ML-based XGBoost approach of \cite{2025arXiv251011132K}. This combined measurement presented here is the one used to define the WAVES target catalogue.

The paper is structured as follows. Section \ref{sect:data} describes the data used to train and calibrate the photo-$z$ measurements, and the catalogue used for their validation\footnote{Throughout the paper, the term "validation" is not used in the usual machine-learning sense. Instead, it refers to the action of quantifying the validity of the photo-$z$ measurements by comparing them with spec-$z$s.}. Section \ref{sect:photo-z_methods} provides an overview of the four different photo-$z$ methodologies used. Section \ref{sect:comb} explains how the four methods were combined into an optimised photo-$z$ estimate, analyses the performance of all five photo-$z$ results, and argues why the target catalogue was done with the combined photo-$z$s. Finally, Sect. \ref{sect:target-slect} describes the criteria for the target selection catalogue and its quality. Throughout this paper, we adopt the $\zeta$ = ln(1+\(z\)) formalism and treat all redshift measurements as $\zeta$, following \cite{2018arXiv181205135B}.

\section{WAVES data}
\label{sect:data}

\subsection{WAVES photometry catalogue}
\label{sect:photometry}

The photo-$z$s were calculated for the whole WAVES photometry catalogue, released in the form of WAVES Quality Controlled (QC) Released Information Pack (RIP) \code{photometry\_profound\_base} version \code{v1}, and available from the WAVES database. This catalogue combines fluxes from the $u$, $g$, $r$, \& $i$ VST bands and the $Z$, $Y$, $J$, $H$, \& $K_s$ VISTA bands.
A detailed description of the creation of the photometry catalogue is presented in \cite{bellstedt2026wideareavistaextragalactic}; however, we provide a brief description of the key details here. 
Multi-band imaging is collated for $\sim$1\,200 square degrees across six distinct regions on the sky. These include the two wide regions WWN and WWS, and the four DDF regions WD01, WD02, WD03, and WD10 (noting that WD23 is contained within WWS). While there are subtle differences in how the photometry catalogues have been derived in the wide versus the DDF regions, they largely follow the same procedure:
\begin{enumerate}
\item Images are warped (Using SWarp/ProPane) onto the same pixel scale (0.3") in $1.2\times1.2$ degree tiles. 
\item A detection image is generated through a stack of the $r$, $i$, $Z$, and $Y$ bands. 
\item \textsc{ProFound} \citep{2018MNRAS.476.3137R} is applied to conduct source detections on the $r+i+Z+Y$ stack. 
\item Fragmented sources are recombined through a semi-automatic process. 
\item Multiband photometry is extracted in a second phase using \textsc{ProFound}. 
\item Extensive postprocessing of the catalogue is conducted, including artefact flagging, stellar masking, stellar ghost masking, foreground source masking, astrometric correction, and duplicate flagging. 
\item Using a combination of TOPz and SFM, the star/galaxy separation is conducted for all sources with $m_Z<22$ \citep[Sect. 4 in][]{bellstedt2026wideareavistaextragalactic}. 

\end{enumerate}

The final product of the photometry catalogue contains 130\,848\,052 detections in total, including 79\,455\,239 unique non-masked astrophysical objects. Moreover, photometry in the GAMA G09 fields was also extracted in the same manner for the purpose of photo-$z$ calibration, leading to 7\,279\,227 detections and 3\,996\,823 non-masked unique sources. G09 is bounded by RA = [129, 141] and Dec = [-2, 3] (the bound limits for the WAVES fields is available in Fig. 1 and Table 1 of \citealt{bellstedt2026wideareavistaextragalactic}) and the per-band image quality and coverage in the field is shown in Appendix \ref{app:G09-photometry}.

\subsection{Spectroscopic redshift sample for training and validation}
\label{subsect:spectroscopic-sample}

The spectroscopic redshift measurements used for training and calibrating the methods were obtained from a combination of measurements from surveys overlapping with the WAVES footprint. This compendium of spectroscopic sources is the result of the progressive growth of spectral datasets in the KiDS area, as seen through \cite{2022A&A...664A.170V, 2024A&A...692A.177J, 2024A&A...686A.170W, 2025arXiv251011132K}. The list of the surveys used for the dataset is: 2dF Galaxy Redshift Survey  \citep[2dFGRS;][]{2001MNRAS.328.1039C}; 2-degree Field Lensing Survey \citep[2dFLenS;][]{2016MNRAS.462.4240B}; Arizona CDFS Environment Survey \cite[ACES;][]{2012MNRAS.425.2116C}; Complete Calibration of the Color-Redshift Relation survey \cite[C3R2;][]{2017ApJ...841..111M, 2019ApJ...877...81M, 2021ApJS..256....9S, 2020A&A...642A.192E}; DEEP2 \citep{2013ApJS..208....5N}; Deep Imaging Multi-Object Spectrograph survey \citep[DEIMOS;][]{2018ApJ...858...77H}; Deep Extragalactic Visible Legacy Survey \citep[DEVILS;][]{10.1093/mnras/sty1553}; Fiber Multi-Object Spectrograph COSMOS \citep[FMOS-COSMOS;][]{2015ApJS..220...12S}; GAMA \citep{2022MNRAS.513..439D} and the GAMA deep fields G15-DEEP and G10-COSMOS \citep{2015MNRAS.447.1014D}; Great Observatories Origins Deep Survey - Chandra Deep Field South \citep[GOODS/CDF-S;][]{2009A&A...494..443P, 2010A&A...512A..12B}; Hectospec COSMOS survey \citep[hCOSMOS;][]{2018ApJS..234...21D}; Large Early Galaxy Astrophysics Census \citep[LEGA-C;][]{2016ApJS..223...29V}; Australian Dark Energy Survey \citep[OzDES;][]{2020MNRAS.496...19L}; Sloan Digital Sky Survey Data Release 14 \citep[SDSS DR14;][]{2018ApJS..235...42A}; \citep[VANDELS;][]{2021A&A...647A.150G}; VIMOS Public Extragalactic Redshift Survey \citep[VIPERS;][]{2018A&A...609A..84S}; VIMOS Ultra Deep Survey \citep[VUDS;][]{2015A&A...576A..79L}; VIMOS VLT Deep Survey \citep[VVDS;][]{2015A&A...576A..79L, 2013A&A...559A..14L}; WiggleZ \citep{2012PhRvD..86j3518P}; and zCOSMOS (priv. comm., M. Salvato).

How the spectroscopic sources were selected from the datasets listed above, and how the match between them and the VST+VISTA photometric detections was done, is described in \citet{2022A&A...664A.170V, 2024A&A...686A.170W}. From the initial dataset of 416\,073 sources, we applied a magnitude cut at $m_Z < 21.2$ and required each of the four photo-$z$ models to have a successful photo-$z$ estimate, following their respective quality criteria. This led to a subset with a total of 341\,113 galaxies that will be referred to as the training catalogue throughout the text.

The catalogue with spectroscopic sources used to assess the quality of the photo-$z$ (Sect. \ref{sect:comb}) was derived from a cross-match of the Dark Energy Spectroscopic Instrument Data Release 1 \citep[DESI DR1;][]{2026AJ....171..285D} catalogue with the galaxies from the WAVES photometric catalogue. This resulted in a total of 761\,668 galaxies with photo-$z$s from the four methods (see Sect.~\ref{sect:photo-z_methods}). By applying the same magnitude cut and successful measurement condition as for the training dataset, we obtained a final source count of 526\,731 galaxies. This dataset is referred to as validation catalogue throughout the text, does not include any duplicate with the training set, and was used for the photo-$z$ quality results in Sect. \ref{sect:comb}. The WW and WD magnitude cuts were applied in the target selection analysis of Sect. \ref{sect:target-slect}, leaving 518\,777 and 557\,291 galaxies with $m_Z < 21.1$ and $m_Z < 21.25$, respectively. We note that the DESI dataset became available after the photo-$z$ calibration and training, and this is why it is used for validation.

\begin{figure}
        \centering
        \includegraphics[width=\linewidth]{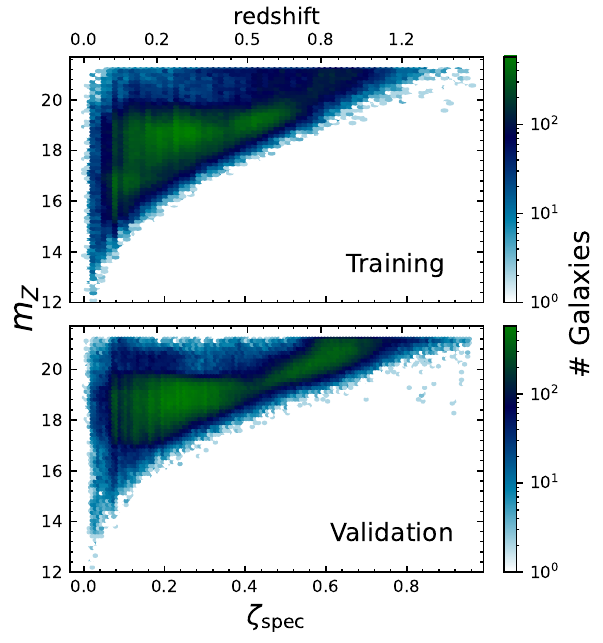}
        \caption{Distribution of the datasets used for training (top) and for validation (bottom) (Sect. \ref{subsect:spectroscopic-sample}) with the sources represented as hexagonal bins, in the space of the VIKING $Z$-band magnitude $m_Z$ as a function of the spectroscopic redshift $\zeta_{\mathrm{spec}}$. The redshift values that correspond to $\zeta$ are included in the top axis.}
        \label{fig:specz-magz_tr+val}
\end{figure}

Figure \ref{fig:specz-magz_tr+val} shows the source density in the spec-$z$ versus $m_Z$ parameter space by means of logarithmic hexagonal bins for the training set (top panel) and DESI-validation set (bottom panel). While there are more low-$\zeta$ bright sources in the training sample, the high-$\zeta$ faint region is better represented in the validation set due to DESI's higher depth. However, the target selection in DESI DR1 was done through magnitude and colour cuts that include fewer faint $m_Z \gtrsim 19.7$ galaxies than what WAVES will observe, especially in the WW redshift region, which may bias the completeness results presented here. The QC RIP \code{redshift\_crossmatch\_external} version \code{v1} corresponds to the WAVES sources crossmatched with spectra and used here, where the redshifts with \code{flag\_2024} = TRUE were available prior to including DESI DR1.



\section{Photo-$z$ methods}
\label{sect:photo-z_methods}

The four photo-$z$ methods were applied to the WAVES photometry (see Sect.~\ref{sect:photometry}) and validated using the DESI spectroscopic validation catalogue (see Sect. \ref{subsect:spectroscopic-sample}). In this section, we describe the theoretical background of the methodologies, the type of data and measurements required for their training, and include relevant details regarding the specific WAVES implementation.

\subsection{Tartu Observatory Photometric redshift}\label{sect:TOPz}

The TOPz model is a Bayesian template fitting photo-$z$ code that generates templates of SEDs through Code Investigating GALaxy Emission \citep[CIGALE;][]{2019A&A...622A.103B} and fits them to the photometric observations. An initial selection of templates is optimised using the spec-$z$ catalogue, aiming to minimise outliers. The fluxes and their uncertainties are corrected for systematic biases and errors between the templates and flux measurements by shifting the flux zero-points. The final PDF is constructed by marginalising over the likelihood of each template being the correct one at a certain redshift. As TOPz is a Bayesian code, it includes the application of a prior, which in this work is obtained from a luminosity function. 

TOPz uses as input the fluxes and flux uncertainties to fit the SEDs, along with the absolute magnitudes to generate the luminosity function prior. TOPz's output is the full posterior photo-$z$ distribution in the $\zeta$ space. The implementation used for the photo-$z$ presented here was the same version of the algorithm presented in \cite{2025A&A...703A.261T}.

\subsection{Scaled Flux Matching}\label{section:SFM}

The SFM model is an empirical photo-$z$ method where the photometric galaxies are matched to spectroscopic galaxies with similar properties. This is done through "close-similarity" between samples in the flux space. One of the most important choices in running SFM is the careful construction of the matching set, which requires reliable spectroscopic and flux measurements. Selecting a high-quality spec-$z$ dataset that is densely populated in the parameter space of the photometric sample is crucial for SFM's performance. The distribution of output weights also has to be considered carefully, as it fine-tunes differently the regions of the resulting photo-$z$ space.  

As described in \cite{2021MNRAS.500.1557B}, SFM's inputs are source fluxes and flux uncertainties given in the form of fractional uncertainties, so that they can be added quadratically. The chi-square to minimise is a function of the distance of the matched fluxes between the spectral and photometric samples. The primary outputs are the weighted mean $\zeta$ of each source and their matches. In addition to this point estimate, the implementation used here builds a full photo-$z$ PDF for every galaxy, evaluated on a fixed $\zeta$ grid. The construction of this PDF is described below.

Each photometric target $g$ is compared with every galaxy $i$ of the matching set, i.e. with every galaxy that has a reliable spectroscopic redshift $\zeta_i$ and valid photometry in the same passbands. Since the two galaxies are not required to have the same luminosity, only the shape of the spectral energy distribution is matched: the fluxes $f^i_j$ of the matching-set galaxy are allowed a free scaling $a$, and the misfit between the two galaxies is
\begin{equation}
    \chi^2_{gi}(a) = \sum_{j=1}^{N_{b}} \frac{\left( f^g_j - a\,f^i_j \right)^2}{(\sigma^g_j)^2} \, \, ,
\label{eq:sfm-chi2}
\end{equation}
where $f^g_j$ and $\sigma^g_j$ are the flux and the flux uncertainty of the target in passband $j$, and the sum runs over the $N_{b}$ passbands in which the target has a valid measurement. Only the uncertainties of the target enter Eq.~\ref{eq:sfm-chi2}, i.e. the matching-set galaxy acts as an empirical, noise-free template of the SED shape.

The scaling is not a free parameter of the fit, since Eq.~\ref{eq:sfm-chi2} is quadratic in $a$ and is minimised analytically under the condition $a \geq 0$; in the following, $\chi^2_{gi}$ denotes this minimum value. This is the "scaled" part of the method: $\chi^2_{gi}$ measures the distance between the two galaxies in flux-ratio (i.e. colour) space and is independent of the overall flux normalisation of the two galaxies, which is exactly the quantity that carries the redshift information for an empirical method.

Every match is converted into a likelihood,
\begin{equation}
    \mathcal{L}_{gi} = \exp \left( -\chi^2_{gi} / 2 \right) \, \, ,
\label{eq:sfm-lh}
\end{equation}
which measures how well the matching-set galaxy $i$ represents the target $g$. For targets that have no close analogue in the matching set, even the best available match has a large $\chi^2$, in which case all likelihoods become vanishingly small and their ratios are determined by the far tail of the exponential rather than by the actual quality of the matches. To avoid this, the $\chi^2$ values of a given target are rescaled by a common factor whenever the best match exceeds a limiting reduced chi-square $\chi^2_{\mathrm{lim}} = 1$,
\begin{equation}
    \chi^2_{gi} \rightarrow \chi^2_{gi} \, \frac{N_{b}\,\chi^2_{\mathrm{lim}}}{\min_i \chi^2_{gi}} \, \, , \quad \mathrm{if} \, \, \min_i \chi^2_{gi} > N_{b}\,\chi^2_{\mathrm{lim}} \, \, ,
\label{eq:sfm-rescale}
\end{equation}
so that the best match of every target is placed at the same reduced chi-square. The rescaling preserves the ranking of the matches while compressing the differences between them, and therefore a target without a good analogue in the matching set receives a correspondingly broader and less informative PDF instead of one dominated by numerical noise.

Each galaxy of the matching set is represented by its own redshift distribution $p_i(\zeta)$, defined on the common grid $\zeta_k$ with $k = 1, \ldots, N_\zeta$ and uniform spacing in $\zeta$. For a spectroscopic matching set this distribution is a delta function at $\zeta_i$, which on the discrete grid is represented by distributing unit probability linearly between the two grid points bracketing $\zeta_i$.

The matching set is not uniformly distributed in redshift, and a match that falls into a densely sampled redshift range is therefore more likely to occur by chance than a match in a sparsely sampled one. To counteract this, every matching-set galaxy is given a weight derived from the stacked redshift distribution of the matching set itself, $n(\zeta_k) = \sum_i p_i(\zeta_k)$, so that the weight of galaxy $i$ becomes
\begin{equation}
    w_i = \sum_k \frac{\bar{n}}{n(\zeta_k)} \, p_i(\zeta_k) \, \, ,
\label{eq:sfm-weights}
\end{equation}
where $\bar{n}$ is the mean of $n(\zeta_k)$ over the grid. For a spectroscopic matching set this reduces to $w_i = \bar{n} / n(\zeta_i)$, i.e. to the inverse of the local density of the matching set at the redshift of the galaxy, so that the weighted matching set becomes effectively flat in $\zeta$. The weights are clipped to the range $\left[ w_{\mathrm{min}}, w_{\mathrm{max}} \right] = \left[ 0.1, 10 \right]$ so that individual galaxies in the least populated redshift bins cannot dominate the result.

The photo-$z$ PDF of the target is then the likelihood-weighted stack of the redshift distributions of all its matches,
\begin{equation}
    p^g_{\mathrm{SFM}}(\zeta_k) = \frac{1}{Z_g} \sum_i w_i \, \mathcal{L}_{gi} \, p_i(\zeta_k) \, \, ,
\label{eq:sfm-pdf}
\end{equation}
where $Z_g$ is a normalisation factor. Because the grid is uniform in $\zeta$, the grid values are directly proportional to the differential distribution $\mathrm{d}P/\mathrm{d}\zeta$. Equation~\ref{eq:sfm-pdf} is a linear mixture of the redshift distributions of the matching-set galaxies and not a product of them: every galaxy that resembles the target contributes to the probability at its own redshift, in proportion to how well its SED matches after the free scaling. For a spectroscopic matching set the PDF is thus a weighted histogram of the redshifts of the matches, and multi-modal PDFs arise naturally whenever a target is matched equally well by galaxies at different redshifts, which is the typical signature of a colour-space degeneracy.

\subsection{Gaussian Process photo-$z$}\label{section:GPz}

The GPz model, introduced in \citet{2016MNRAS.455.2387A, 2016MNRAS.462..726A}, is a ML non-parametric regression algorithm based on Gaussian Processes \citep[GP;][]{2006gpml.book.....R}. A standard GP model considers that the data can be described as a collection of random variables, each drawn from a Gaussian distribution, so that they form a multivariate normal distribution that can be used to fit the data. GPz makes use of sparse GPs, which consider different subsets of the model's parameter space separately. This reduces the model's computational complexity and allows for applying Cost-Sensitive Learning (CSL), which weights independently different regions of the parameter space and can be used to tailor the model's parameters to a particular science goal, such as the WAVES target selection. It also allows for using data with heteroscedastic errors, such as those in the diverse galaxy populations used for photo-$z$ modelling. The addition of Gaussian Mixture Models (GMMs), first included in \cite{2020MNRAS.498.5498H}, helps the analysis by identifying populations within the data's colours-magnitude space that can then be used to define the parameter subsets. The GPz methodology used for the WAVES implementation follows that presented by \cite{2022MNRAS.512.3662D}, with modifications to several specific details to reflect the differences in photometric data properties and scientific goals for this application.

We use GPz taking as inputs the \code{asinh} magnitudes \citep{1999AJ....118.1406L}, and thus the image flux zeropoints, together with flux uncertainties. For the application to the WAVES photometry, training and prediction is performed using the \textsc{ProFound} colour fluxes, with corresponding \code{asinh} magnitudes and uncertainties calculated using a variable softening parameter, $b$ (see Eq. 1 and 2 of \citealt{2022MNRAS.512.3662D}), to account for the significantly varying depths within fields. Specifically, $b$ for each filter is defined using the median uncertainty (assuming background dominated flux uncertainties) of all sources contained within the nearest order-7 \texttt{HEALpix} pixel \citep{2005ApJ...622..759G}.

For its training ground truth, GPz requires spectroscopic redshifts for galaxies with similar photometry and can include QSOs and AGNs. Motivated by the need to constrain photo-$z$s within WAVES-Deep fields beyond the bright optical selection, all robust spectroscopic redshifts from the training parent sample presented in Sect.\,\ref{subsect:spectroscopic-sample} were used for training GPz.

As highlighted by \citet{2020MNRAS.498.5498H}, various augmentations to the simplest GPz training approach can lead to improvements in both the precision/accuracy of predictions and the speed or efficiency of training models. 
\citet{2022MNRAS.512.3662D} employ both CSL weighting and the division of populations using GMMs in their final trained models.
Here, following experimentation with preliminary datasets, GPz training and prediction was performed with a flat CSL weight (i.e. $w=1$) but with the population split into 6 sub-samples based on a 3-dimensional GMM. We follow the method outlined in Sect 3.1 of \citet{2022MNRAS.512.3662D}, splitting the training sample into 6 mixtures based on the distribution of a reference photometric sample (in this case the full WD02 photometry catalogue) in the following colour-magnitude space: $g_{\text{c}}-r_{\text{c}}$, $J_{\text{c}}-K_{\text{c}}$ and $Z_{\text{c}}$, where the $\text{c}$ suffix corresponds to the \textsc{ProFound} colour \code{asinh} magnitudes derived in \cite{bellstedt2026wideareavistaextragalactic}.

For training the GPz models, we use a total of 500 basis functions with each mixture assigned a minimum of 20 basis functions plus a fraction of the remaining basis functions assigned proportional to $\sqrt{N_{\text{train}}}$, where $N_{\text{train}}$ is the number of training sources in each mixture.
Unlike \citet{2022MNRAS.512.3662D}, where the basis functions were divided evenly between mixtures, assigning them proportional to the training sample size was found to reduce over-fitting and ensure that parts of parameter space with good representation (e.g. luminous red galaxies) could exploit increased model complexity. 
We note, however, that any gains relative to other approaches were relatively small and the input photometry and overall training sample properties dominate the resulting photo-$z$ prediction quality.
When training each GPz model for a given mixture, 70\% of the assigned training sample was used for model training, with 20\% used for validation (to prevent over-fitting) and a final 10\% retained for independent testing and calibration of the photo-$z$ uncertainties. 

As with many photo-$z$ methods, GPz outputs can be over- or under-confident with respect to the uncertainties predicted for individual uncertainties \citep[see e.g.][]{2018MNRAS.475..331G}.
We therefore use the 10\% testing sample to calibrate the widths of the Gaussian uncertainties predicted by GPz.
Following the approach of \citet{2022MNRAS.512.3662D}, the standard deviations of the predicted Gaussians are scaled as a linear function of the $Z_{\text{c}}$ magnitude, where the slope and intercept are optimised by minimising the Euclidean distance between the observed cumulative distribution of credible interval \citep[see][]{2016MNRAS.457.4005W} and the ideal truth (i.e. a 1:1 line).

\subsection{Machine Learning with XGBoost}\label{section:MLz}

The Machine Learning (ML) model, presented in \cite{2025arXiv251011132K}, uses the tree-based methodology eXtreme Gradient Boosting \citep[XGBoost;][]{10.1145/2939672.2939785}. Decision trees are constructed from a sequence of cuts applied to the data features that subdivide the dataset. In our context, these cuts are applied to the colours and fluxes of galaxies. One example would be the condition pair $m_Z > 17$ and $m_Z \leq 17$, which separates the galaxies into two groups or "branches". This split of the input data can be followed either by further branching cuts or by "tree leaves" that correspond to an output subset. The combination of branches and leaves creates the decision tree.

XGBoost relies on the Classification And Regression Trees \citep[CART;][]{CART_Leo_Breiman_Jerome_Friedman_etal} algorithm, that creates tree branches through the optimization of a loss function. These branches are formed by binary cuts similar to the example above. CART trees are integrated into XGBoost using Gradient Boosting \citep{10.1214/aos/1013203451}, which is an ML technique that ensembles multiple "weak learners", forming a more powerful model. Gradient-boosted trees add CART single-branch trees sequentially. The resulting output numbers of the ensemble's leaves -- typically the average of the sources in the leaf -- can be compared to some known property, analogously to a supervised ML model.

The XGBoost implementation for this work was designed to solve a binary classification problem, where the two classes were defined with respect to a redshift value $\zeta_{\mathrm{lim}}$. A galaxy with a redshift below $\zeta_{\mathrm{lim}}$ belonged to class 1 and otherwise to class 0. This was motivated by the binary character of the WW $z$ < 0.2 target condition. The training was performed for 250 values on the grid $\zeta \in$ [0.0028,  1.3835], forming for each galaxy a set of 250-point probabilities that resembles the cumulative distribution function (CDF) of the photo-$z$ PDF. In order to transform the ML probabilities to a PDF, a three-Gaussian fit was done to each CDF and the PDF was then obtained as the derivative of the CDF with respect to $\zeta$, providing a smooth PDF.

In the \cite{2025arXiv251011132K} WW implementation, the input training data was the same as described in Sect. \ref{subsect:spectroscopic-sample}, given as 9 fluxes and 36 colours. The data was split randomly, resulting in 80\% for training and 20\% for the test set. The XGB model, the \code{xgboost} library was applied through the Scikit Learn API \citep[\code{scikit-learn};][]{pedregosa2011scikit}.

\section{Combined Photo-$z$ posterior distribution}
\label{sect:comb}

We present how the four models were combined into a single photo-$z$ and the quality of the results. The metrics for each model were obtained from the PDFs in $\zeta$ space, using the weighted posterior of the highest peak $\zeta_{\mathrm{best}}$ as the resulting output $\zeta$ throughout the text.

\subsection{Design of the combination}
\label{subsect:comb-construction}

In order to combine the different photo-$z$ estimations, the resulting PDFs were averaged using logarithmic pooling \citep[e.g.][]{e942d0d8-3930-31e4-87cb-214d7167429a, log-pool-ref2}. Logarithmic pooling consists of adding each PDF logarithmically, providing a weighted combination of the PDFs shape, contrary to a linear average that would stack the PDFs. Consequently, if a single model has zero probability for a given $\zeta$, this is maintained multiplicatively and the combined PDF is also 0. The logarithmic pooling equation for the combined PDF a galaxy $p^g_{\mathrm{comb}}(\zeta)$ is:
\begin{equation}
    p^g_{\mathrm{comb}}(\zeta) = \frac{1}{Z_{\mathrm{norm}}} \prod_i[p^g_i(\zeta)]^{\alpha_i} \, \, ,
\label{eq:log-pooling}
\end{equation}
where $\alpha_i$ is the weight applied to each model's PDF and $Z_{\mathrm{norm}}$ is a normalization factor obtained from $\int \prod [p^g_i(\zeta)]^{\alpha_i}$. The weights are defined to satisfy the condition $\sum \alpha_i = 1$.

The weights that showed the best results in the training data were those set to be equal for each model. Thus, ${\alpha_i}$ are defined to be 1/$N$ with $N$ being the number of models available for a given galaxy. We also experimented with optimised weights, but this did not improve the photo-$z$ quality.

\subsection{Comparison between Training and Validation}
\label{subsect:comp-train-valid}

As indicated in Sect. \ref{subsect:spectroscopic-sample}, we consider only galaxies in the validation set that have successful photo-$z$ estimation for the four individual models, in order to compare all models using the same dataset. Thus, $\alpha_i$ = 1/4 for all methods and galaxies.

\begin{figure}
        \centering
        \includegraphics[width=\linewidth]{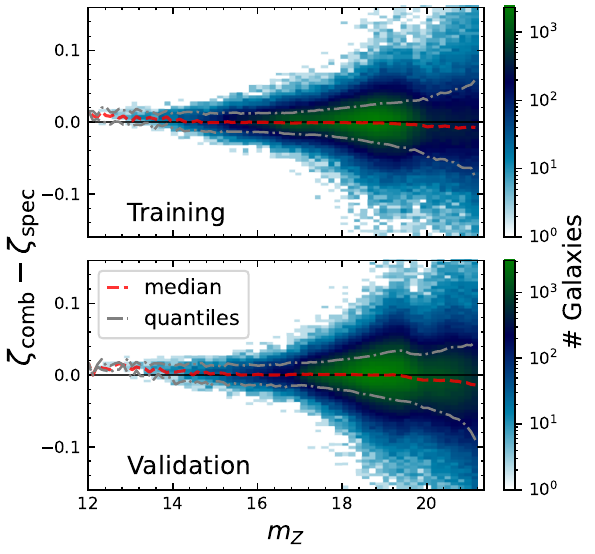}
        \caption{Variation of the difference between the combined photo-$z$ and the spec-$z$ ($\Delta \zeta$) across the $Z$-band magnitudes ($m_Z$) depicted as a 2D histogram. The colour bar shows the number density of the 2D bins. The distribution of $\Delta \zeta$ across magnitude bins is described by the red dashed lines showing its median, and by the gray dash-dot lines showing its 10 and 90 percentiles. The thick black horizontal line corresponds to $\Delta \zeta = 0$.}
        \label{fig:comb-specz}
\end{figure}

\begin{figure*}
        \centering
        \includegraphics[width=\linewidth]{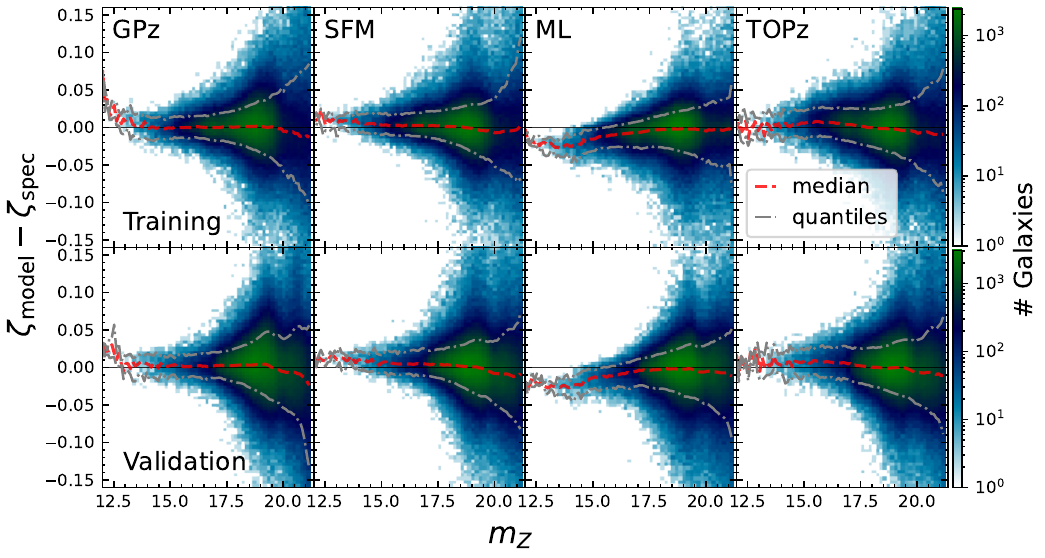}
        \caption{Analogous plots to Fig. \ref{fig:comb-specz} for the four models GPz, SFM, ML, and TOPz from left to right. The training and validation data are shown in the top and bottom row respectively, using a common colour bar for the four panels in each row.}
        \label{fig:4m-specz}
\end{figure*}

Figures \ref{fig:comb-specz} and \ref{fig:4m-specz} show, through a 2D histogram, the discrepancy between the photo-$z$ and spec-$z$ measurements ($\Delta \zeta = \zeta_{\mathrm{model}} - \zeta_{\mathrm{spec}}$, equivalent to $\Delta z / (1+z) $ for small redshift) for the combined and individual models obtained for the galaxies in our two samples. All methods present the expected broadening of the $\Delta \zeta$ distribution towards fainter magnitudes due to the bigger sample of faint sources and their lower S/N. The distribution of densest bins, in green, gets progressively wider from bright sources up to $m_Z \simeq$ 19.5. Beyond this magnitude, the dense region narrows for the validation set and almost disappears for the training set, where there are fewer faint galaxies. This pattern can be seen in Fig. \ref{fig:specz-magz_tr+val} and depicts how different the DESI catalogue is with respect to the compilation of spectra in the KiDS footprint.


The median $\Delta \zeta$ line in Fig. \ref{fig:comb-specz} is close to zero for both datasets, but it departs from that value for faint validation sources. This is expected as the training set is less populated. The 10 and 90 percentile wings are similarly wide, indicating the training set is representative enough for a successful validation. Nonetheless, both the median and quantile lines in the validation set show a negative bias shift, indicating a bias in the measurement that causes the photo-$z$s in the DESI faint data region to be underestimated.

In Fig. \ref{fig:4m-specz}, the four models are depicted from left to right: GPz, SFM, ML, and TOPz. For the training data, the median for GPz, SFM, and TOPz indicates positive $\Delta \zeta$ for bright sources, close to zero for intermediate magnitude ones, and negative for faint ones. On the contrary, bright sources in the ML panel have negative median $\Delta \zeta$ while it is close to zero for faint sources. All models show a negative shift in $\Delta \zeta$ for median and quantile lines for the validation set at the faint end, analogous to Fig. \ref{fig:comb-specz}.


\begin{figure}
        \centering
        \includegraphics[width=\columnwidth]{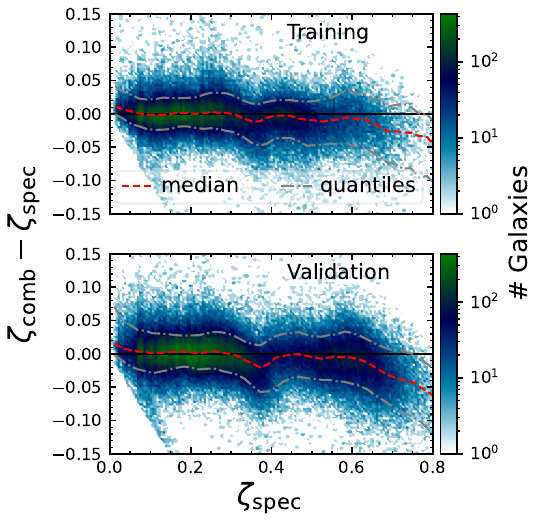}
        \caption{Residual in the photometric redshift estimation $\Delta\zeta$ for the combined model, as a function of spectroscopic redshift $\zeta_{\mathrm{spec}}$. The red dashed line shows the running median, and the grey dot-dashed lines mark the 10th and 90th percentiles in bins of $\zeta_{\mathrm{spec}}$. The upper and lower rows of panels correspond to the training and validation sets, respectively.}
        \label{fig:comb_deltazetavspec_zeta}
\end{figure}

\begin{figure*}
        \centering
        \includegraphics[width=\linewidth]{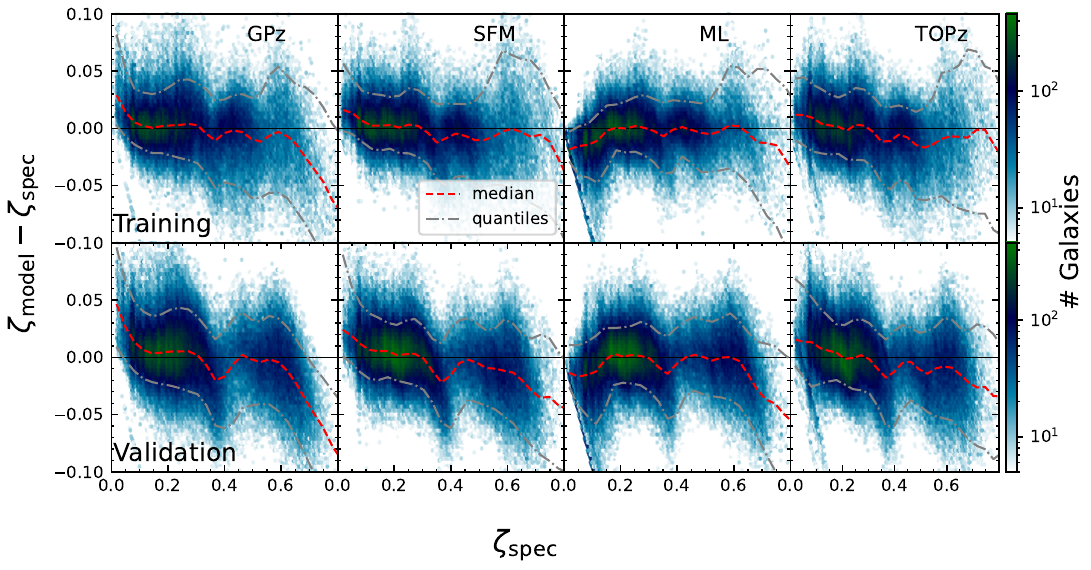}
        \caption{Accuracy of the $\zeta$ estimates (in terms of residuals $\zeta_\text{model} - \zeta_\text{spec}$) for the 4 methods as a function of the spectroscopic redshifts ($\zeta_\text{spec}$) for the training (validation) set in the upper (bottom) panels. The red line is the running median and the grey lines are the 10th and 90th percentiles.}
        \label{fig:delta_eta_model_zeta_spec}
\end{figure*}

The $\zeta_{\mathrm{spec}}$ versus  $\zeta_{\mathrm{comb}}$ -- $\zeta_{\mathrm{spec}}$ plots in Fig. \ref{fig:comb_deltazetavspec_zeta} show how the high $\zeta$ sources are the main drivers of the $\Delta \zeta$ negative shift. The plot indicates both training and validation follow the one-to-one line up to $\zeta \simeq$ 0.6 ($z \simeq$ 0.822), where the photo-$z$s begin to follow a trend of underestimated values. This $\Delta \zeta$ negative shift seems clearer and appears at high $\zeta$, which can be expected again due to the lower representation of high-$\zeta$ sources in the training sample.

Figures \ref{fig:comb_deltazetavspec_zeta} and  \ref{fig:delta_eta_model_zeta_spec} show how well the photometric redshift estimates given by different models agree with the spectroscopic redshifts. For the low redshift range $0<\zeta<0.1$ ($0<z\lesssim0.105$), all models except the ML one show consistent overprediction of the photo-$z$s, whereas ML underpredicts, as shown by the inconsistent median (red dashed line) in the figure. Figures \ref{fig:zeta_model_zeta_spec} and \ref{fig:comb_zetavspec_zeta} in Appendix \ref{app:comp_plots} show the estimated photo-$z$ in terms of $\zeta$ by combined and individual models as a function of $\zeta_{\mathrm{spec}}$ for better visualisation.

Around $\zeta \simeq$ 0.35 ($z \simeq$ 0.419), there is a bump of negative $\Delta \zeta$, likely associated with a reduced number of spectra available. Both training and validation sets show a bimodal distribution of the redshifts with a minimum in between. In the training set, the majority of spectroscopic sources with $\zeta \lesssim 0.35$ come from GAMA and those with $\zeta \gtrsim 0.35$ from SDSS. In the validation set, those with $\zeta \lesssim 0.336$ ($z \simeq$ 0.4) come from the DESI Bright Galaxy Sample \citep[BGS;][]{2023AJ....165..253H}, and those with  $\zeta \gtrsim 0.336$ from the DESI Luminous Red Galaxies set \citep[LRG;][]{2023AJ....165...58Z}. Therefore, the bias arises from the heterogeneous redshift distribution caused by the different target selections of each survey.


Around $\zeta \simeq$ 0.6 ($z \simeq$ 0.822), the median and quantiles are very similar for validation and training, showing the good extrapolation of the calibration measurements. Towards the far end, $\Delta \zeta$ drops to a negative bias of more than 0.05, showing the limitation of the photo-$z$s. 
There's a diagonal streak in Fig. \ref{fig:comb_deltazetavspec_zeta} showing that estimates of redshift are $\sim 0$ for $\zeta_{\mathrm{spec}}$ up to 0.15 for $\zeta_{\mathrm{comb}}$ (Fig. \ref{fig:comb_zetavspec_zeta}) and up to 0.1 for $\zeta_{\mathrm{model}}$ for GPz, ML and TOPz (Fig. \ref{fig:delta_eta_model_zeta_spec}, \ref{fig:zeta_model_zeta_spec}). One of the reasons for this is the under-representation of these low-redshift galaxies in the training set.

To conclude, the comparison of $\zeta$ measurements between the training and validation datasets indicates that the calibration has been done correctly and can be extrapolated to other sources in similar magnitude-redshift space. Furthermore, the results show that the DESI DR1 faint sources are overall correctly retrieved, although they are more sparsely populated in the training set.

\subsection{Comparison between models}

\begin{table*}
  \centering
  \caption{Statistics of the photo-$z$ estimations for the validation data. Every row is described in the text. The best value of each statistic among the five methods is marked in bold.}
    \begin{tabular}{r | c  c c c c }

    \hline \hline  
    & Combined & GPz & SFM & ML & TOPz \\
    \hline
    median($\Delta \zeta$) & $-0.00163$ & $0.00074$ & $\bm{-0.00043}$ & $-0.00363$ & $-0.00143$ \\
    mean($\Delta \zeta$) & $-0.00341$ & $\bm{-0.00106}$ & $0.00177$ & $-0.00634$ & $-0.00163$ \\
    |$\Delta \zeta$| > 0.1 & \textbf{1.61\%} & 2.76\% & 2.95\% & 2.03\% & 2.38\% \\
    |$\Delta \zeta$|/$\sigma_{\mathrm{phot}}$ > 3 & \textbf{0.75\%} & 2.01\% & 1.85\% & 1.51\% & 1.13\% \\
    $\sigma(\Delta \zeta)$ & \textbf{0.0398} & 0.0447 & 0.0602 & 0.0432 & 0.0490 \\
    $\sigma_{\mathrm{NMAD}}(\Delta \zeta)$ & \textbf{0.0227} & 0.0273 & 0.0243 & 0.0234 & 0.0256 \\
    \hline

    
  \end{tabular}
  \label{tab:statistics_combined}
  \tablefoot{$\sigma_{\mathrm{phot}}$ is the standard deviation of the best-peak redshift measured from the photo-$z$ posterior.}
\end{table*}

Table \ref{tab:statistics_combined} shows various metrics calculated for the validation sample that allow us for the comparison between the combined photo-$z$ and each photo-$z$ code. The median (1st row) and mean (2nd row) of $\Delta \zeta$, computed over all galaxies, indicate how biased each model is on average. The outlier statistics are defined as the percentage of galaxies with a $\Delta \zeta$ discrepancy larger than 0.1 (3rd row) or larger than 3 times the galaxy's $\sigma_{\mathrm{phot}}$ (4th row). The $\sigma_{\mathrm{phot}}$, corresponding to \code{zeta\_best\_sigma} in the associated catalogue/RIP, is obtained as the standard deviation of the highest peak. The last two rows describe the dispersion of $\Delta \zeta$ through the standard deviation (\code{$\sigma$}) and the normalized median absolute deviation (\code{$\sigma_{\mathrm{NMAD}}$}), calculated as follows:

\begin{equation}
  \sigma_{\mathrm{NMAD}} = 1.4826  \times \mathrm{median(|}\Delta \zeta - \mathrm{median(}\Delta \zeta \mathrm{)}\mathrm{|)} \, ,
  \label{eq:sigma_nmad}
\end{equation}
where the scaling factor 1.4826 is introduced for $\sigma_{\mathrm{NMAD}}$ to be a consistent estimator of $\sigma$ for a normal distribution.

The absolute values of both the median and mean biases are smaller for the combined model than what the ML method gives, although higher than for the other three. As these biases are within the $\sigma$ of each distribution, this does not imply inconsistency in the results, although may hint at a model-dependent photo-$z$ shift. The outlier fractions of the combined model are the smallest in both metrics, followed by TOPz and ML, while both GPz and SFM have the most outliers. The three $\sigma$ statistics indicate that the combined method has a smaller $\Delta \zeta$ dispersion with respect to each of the individual methodologies.

\begin{figure}
        \centering
        \includegraphics[width=\linewidth]{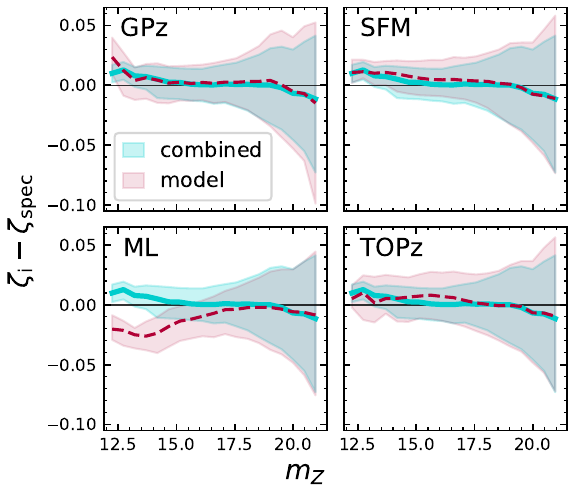}
        \caption{Comparison between the combined model (blue colours) with each individual case (red, one per panel) of the $\zeta_{\mathrm{i}} - \zeta_{\mathrm{spec}}$ versus $m_Z$ quantile regions in Figs. \ref{fig:comb-specz} and \ref{fig:4m-specz}, for the validation set. These distributions are the same as in Figures \ref{fig:comb-specz} and \ref{fig:4m-specz}.}
        \label{fig:mod-medians}
\end{figure}

Figure \ref{fig:mod-medians} compares the median and quantile regions of the combined model depicted in Fig. \ref{fig:comb-specz} with the distribution of the four individual panels in Fig. \ref{fig:4m-specz}, shown in blue and red colours, respectively. This illustrates how the combined model's $\Delta \zeta$ distribution across magnitudes is narrower and closer to $\Delta \zeta$ = 0 for all models in most of the magnitude range.

The two arguments in favour of the combined photo-$z$s based on Table \ref{tab:statistics_combined} and Fig. \ref{fig:mod-medians} supports its choice for the WAVES target selection. Firstly, the combined photo-$z$s have fewer outliers and smaller overall $\sigma$ statistics, potentially reducing the amount of sources with "strongly mistaken" measurements. Secondly, the distribution of $\Delta \zeta$ across magnitudes in the validation set is closer to 0 and narrower in the 10/90 quantiles. This is especially relevant for the faintest area where the survey's main new discoveries will appear.

\subsection{Statistics of the Combined photo-$z$}
\label{sect:comb-stats-good}

\begin{figure}
        \centering
        \includegraphics[width=\linewidth]{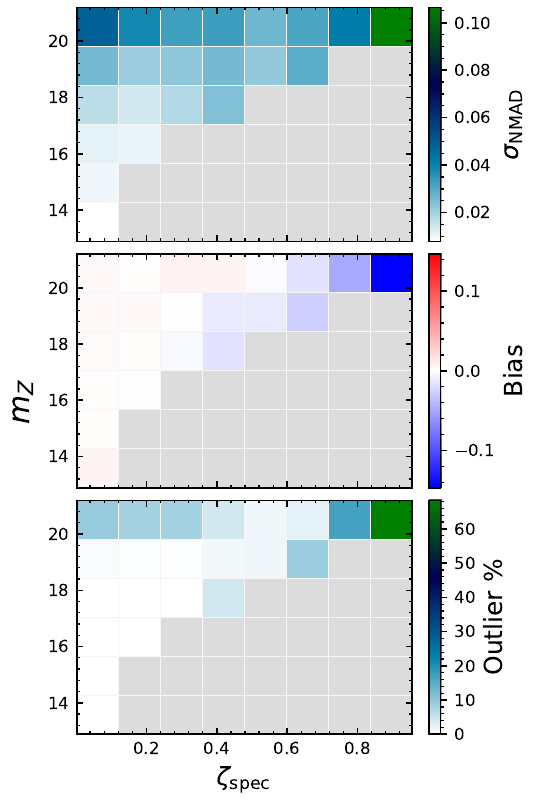}
        \caption{Statistics of the combined photo-$z$ on the validation set. The three panels show a 2D histogram in the $\zeta_{\mathrm{spec}}$ versus $m_Z$ space with different statistics represented as the colour-bars, calculated using only the objects that fall into the specific $\zeta_{\mathrm{spec}}$ and $m_Z$ bin. For bins with fewer than 100 galaxies, the parameter values are omitted in light gray. \textit{Top panel}: the $\sigma_{\mathrm{NMAD}}$ values calculated using Eq. \ref{eq:sigma_nmad}. \textit{Central panel}: the median bias, shown using a cool-warm colour-bar that highlights positive or negative biases in red and blue, respectively. \textit{Bottom panel}: outlier fraction defined as the percentage of galaxies deviating more than $|\Delta \zeta_{\mathrm{comb}}| > 0.1$ with respect to the median in each bin.}
        \label{fig:stats-comb}
\end{figure}

Figure \ref{fig:stats-comb} presents the quality of the combined photo-$z$s measured in the validation set by calculating three quality statistics in each bin on a 2D grid defined in the $\zeta_{\mathrm{spec}}$ and $m_Z$ space. These statistics are the \code{$\sigma_{\mathrm{NMAD}}$} (Eq. \ref{eq:sigma_nmad}, top panel), the median bias (middle panel), and the percentage of outliers with $|\Delta \zeta_{\mathrm{comb}}|$ > 0.1 (lower panel, analogously to the 3rd row of Table \ref{tab:statistics_combined}). The calculations are done for the galaxies within the given bin, excluding bins with fewer than 100 galaxies.

The $\sigma_{\mathrm{NMAD}}$ top panel shows that the results are less precise for high $m_Z$, as indicated by the wings of the $\Delta \zeta$ distributions in Figure \ref{fig:comb-specz}. The region with fewer sources in to the top-left (faint low-$\zeta$ sources) and the top-right (faint high-$\zeta$) corners of Fig. \ref{fig:specz-magz_tr+val} show the largest deviations. The middle panel shows similar trends with a slightly positive bias in the high-$m_Z$ and low-$\zeta$ region, and a predominantly negative bias in the high-$m_Z$ and high-$\zeta$ edge. The bottom panel shows that the outlier rate increases for fainter sources, as the bins that cover the fainter edge of the distribution show more outliers, especially for larger $\zeta_{\mathrm{spec}}$. This corresponds to the increased negative bias for high $\zeta_{\mathrm{spec}}$, as shown in Fig. \ref{fig:comb_deltazetavspec_zeta}.

The most noticeable feature of Fig. \ref{fig:stats-comb} is found in the highest $m_Z$ and $\zeta$ bin. It has a large $\sigma_{\mathrm{NMAD}}$ of more than 0.1, which is $\sim$5 times larger than the $\sigma_{\mathrm{NMAD}}$ for the whole sample (Table \ref{tab:statistics_combined}). Moreover, its negative bias of -0.1 is $\sim$100 times more than the median bias of the whole dataset, and the outlier rate is more than 60\%. Thus, the 980 galaxies contained in the bin have a wide spread of $\zeta_{\mathrm{comb}}$ results, which can be confirmed when inspecting the histogram of $\Delta \zeta$ and comparing it with other bins with similar data counts. Figure \ref{fig:hists_stats-comb} in Appendix \ref{ap:bad_bin} shows how the histogram of this bin (red in Fig. \ref{fig:stats-comb-x4}) compares to a bin with better statistics (dark orange) but a similar number of sources. It indicates the red bin has a very widely spread $\Delta \zeta$ distribution, which justifies the statistics obtained.

For the training set, the same bin includes 179 galaxies with a $\sigma_{\mathrm{NMAD}}$ of 0.21, a bias of around $-0.2$, and a $|\Delta \zeta_{\mathrm{comb}}|$ > 0.1 outlier fraction of 70\%. It can also be seen in Fig. \ref{fig:specz-magz_tr+val} that there are very few galaxies for $\zeta \gtrsim$ 0.84 ($z \gtrsim$ 1.3, lower limit of the so-called redshift desert) and $m_Z \gtrsim 20$. These drastic statistics are therefore due to the small sample available for calibrating/training within the bin.

\begin{figure}
        \centering
        \includegraphics[width=\linewidth]{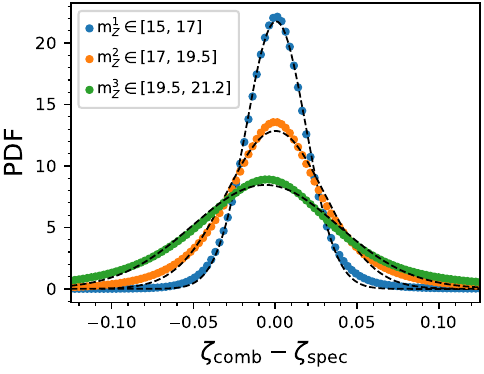}
        \caption{Stacked PDFs in $\zeta$ space for three m$_z$ magnitude bins. They were obtained transforming the percentiles into PDF values, then applying a $-\zeta_{\mathrm{spec}}$ shift, followed by interpolating the values to a pre-defined common grid, and finally averaging the grid values by the mean for each bin. Fits of the stacked PDF in the  zeta space to a Gaussian are shown in black dashed lines.}
        \label{fig:cent-stck-pdf}
\end{figure}

Stacking the PDFs of multiple galaxies $p^g_{\mathrm{comb}}(\zeta)$ can also provide valuable information on the quality of the measurements, showing whether the measurement errors tend to a normal distribution. The stacking has been done using the PDFs available in the RIP repository in the form of percentiles. Once percentiles have been transformed into PDFs (see Appendix \ref{ap:pdf-from-perct}) they are shifted by $- \zeta_{\mathrm{spec}}$ to enable the direct comparison of the PDFs' offset with respect to the spectroscopic measurements. Every galaxy's PDFs are transported to the same $\zeta$ grid prior to stacking them, as the percentiles describe the PDFs through $\zeta$ values that change from galaxy to galaxy.

Figure \ref{fig:cent-stck-pdf} shows the stacked PDFs of galaxies in three magnitude intervals: $m^1_Z \in$ [15, 17], $m^2_Z \in$ [17, 19.5], and $m^3_Z \in$ [19.5, 21.2], and how they correspond consistently to a Gaussian distribution. This indicates that, while each individual PDF can have complex shapes, the results can be studied using the statistics of Sect. \ref{sect:comb-stats-good}. The width of the PDF is larger for the fainter sources, as expected given the results above, with a standard deviation of 0.018, 0.03, and 0.045 for the $m^1_Z$, $m^2_Z$, and $m^3_Z$ bins, respectively. The smallest offset of the Gaussian is for the intermediate bin, $m^2_Z$, with a value of $6\cdot10^{-6}$. The bright bin, $m^1_Z$, has an offset of $4.9\cdot10^{-4}$, although it is worth noting that it does not include the very bright end $m_Z <$ 15, which would increase the offset. The faintest bin, $m^3_Z$, has a higher offset of $-6.1\cdot10^{-3}$, again as expected given the magnitude-dependent results shown above.

\begin{figure}
        \centering
        \includegraphics[width=\linewidth]{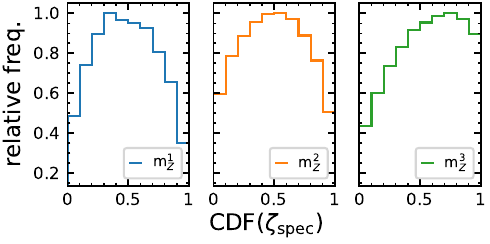}
        \caption{PIT for the three magnitude intervals used in Fig. \ref{fig:cent-stck-pdf} using the same colours. Obtained from the histogram of the CDF values at the spec-$z$ point for the galaxies in each magnitude range. The y-axis normalization is set to one at the bin with most sources.}
        \label{fig:pit-3mags}
\end{figure}

The width of the stacked distributions in Fig. \ref{fig:cent-stck-pdf} also contains the information of how dispersed the PDFs are with respect to the spec-$z$, and this can be extracted by means of the Probability Integral Transform \citep[PIT;][]{PIT_gneiting}. The PIT is obtained as the histogram of each source’s CDF evaluated at its spec-$z$, CDF$(\zeta_{\mathrm{spec}})$. A uniform PIT indicates a set of well-calibrated PDFs \citep{2018A&A...609A.111D}. This is analogous to considering the stacked PDFs and finding that the spec-$z$s are distributed homogeneously across the resulting stacked peaks. As Fig. \ref{fig:pit-3mags} shows, the PIT plots for the three magnitude intervals have a convex shape, meaning that PDFs are overdispersed because there are fewer sources with CDF$(\zeta_{\mathrm{spec}})$ around 0 and 1, i.e., the average dispersion of the dataset's PDFs is wider than the scatter of the spec-$z$ residuals. This can be expected partially because of the nature of the PDF combination (see Ap. \ref{ap:log-pool} for an illustrative example), where the single model PDF peaks are combined with the same weight and thus will contribute to widen the PDF shape if they do not share the exact same peak.



\section{Target selection for spectroscopy}
\label{sect:target-slect}

To select the WAVES target sources, we calculated the cumulative probabilities at the target thresholds of $z=0.2$ ($P_{z<0.2}$) for WW and $z=0.8$ ($P_{z<0.8}$) for WD. These redshift thresholds correspond to $\zeta = 0.182$ and $\zeta = 0.588$, respectively. The probability limit was then chosen as the value that achieves a total completeness of 96\% in the training sample. For the WW survey, the probability cut was $P_{z<0.2} = 0.14$, and for WD $P_{z<0.8} = 0.24$. Thus, for a galaxy to be part of the WW target catalogue, its $P_{z<0.2}$ must be higher than 0.14.

\begin{figure*}
        \centering
        \includegraphics[width=\linewidth]{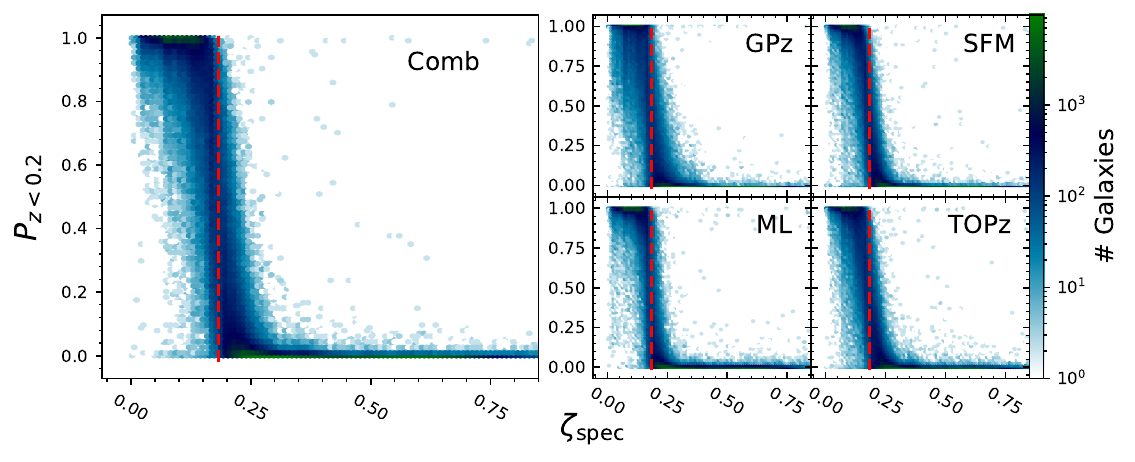}
        \caption{Probability of the validation galaxies to have a combined photo-$z$ under the WW target threshold $z < 0.2$ ($\zeta \lesssim 0.182$, vertical dashed red line), shown with respect to the spectroscopic $\zeta_{\mathrm{spec}}$ measurement. The colour-bar corresponds to the number of galaxies in the hexagonal bins.}
        \label{fig:target-WW}
\end{figure*}

\begin{figure*}
        \centering
        \includegraphics[width=\linewidth]{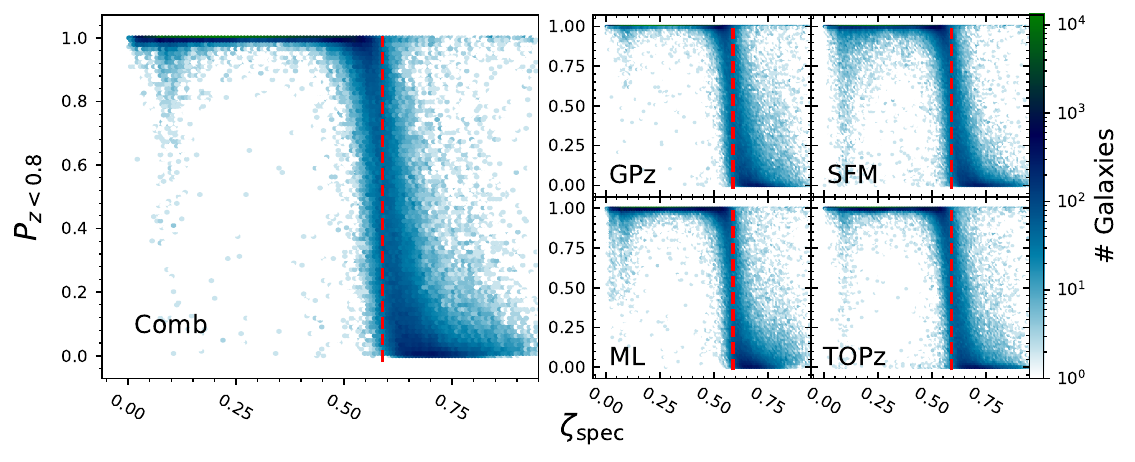}
        \caption{Analogous to Fig. \ref{fig:target-WW} but for WD considering photo-$z$s under the WD threshold value $z < 0.8$ ($\zeta \lesssim 0.588$).}
        \label{fig:target-WD}
\end{figure*}

Figures \ref{fig:target-WW} and \ref{fig:target-WD} illustrate how the target selection criterion is satisfied by comparing the galaxies' $\zeta_{\mathrm{spec}}$ with $P_{z<0.2}$ and $P_{z<0.8}$ for the five models. The galaxies used are those from DESI DR1 within the WW and WD magnitude cuts (see Sect \ref{subsect:spectroscopic-sample}). The 2D histograms show the number of galaxies per bin. All five panels in Fig. \ref{fig:target-WW} show a similar distribution of sources with two dense regions in green indicating bins with $\sim$10$^4$ galaxies. One region is populated by galaxies correctly fulfilling the target criterion (True Positives, TPs) with, around $P_{z<0.2} \simeq 1$ and $\zeta_{\mathrm{spec}} \lesssim$ 0.182, and the other by galaxies that are successfully not considered targets (True Negatives, TNs) with $P_{z<0.2} \simeq 0$ and $\zeta_{\mathrm{spec}} \gtrsim$ 0.182. This implies that the regions corresponding to TP and TN target results are densely populated, indicating an overall successful target selection. Nonetheless, the spread of sources around the target boundary in the whole probability range suggests the presence of outliers. A similar trend can be seen for WD in Fig. \ref{fig:target-WD} but with lower source density in the $P_{z<0.8} \simeq 0$ and $\zeta_{\mathrm{spec}} \gtrsim$ 0.588 due to the smaller number of sources at high-$z$. A cloud of galaxies with $\zeta \lesssim 0.2$ ($z \lesssim 0.221$) appears in all the panels of Fig. \ref{fig:target-WD}. These correspond to faint $m_Z > 20$ galaxies of PDFs with multiple peaks covering a wide range of $\zeta$, such that a substantial fraction of each PDF lies on both sides of the target selection threshold.

Table \ref{tab:conf_metrics} lists the WW and WD target selection performance metrics from the validation set defined in Sect. \ref{subsect:spectroscopic-sample}, computed after applying the respective probability cuts. The Table indicates that WAVES would have a high completeness for the DESI DR1 validation sample, supporting that the survey can reach its scientific goals. The purity is high for WD and relatively good for WW. However, the spec-$z$ dataset is undersampled at the faint, red end, making the purity estimation likely overestimated due to the lack of sources. WAVES will, in fact, be the first wide area spectroscopic survey exploring the faint magnitude, low-redshift regime. WD will provide a benchmark sample for the WW purity given it is deeper, so that future WAVES photo-z/target selection work will be conducted when 4MOST observations are ongoing. Those sources in WW with $z$ > 0.2 will not contribute to read the WW complete survey, but will still be useful for future photo-$z$ calibrations and other science goals. We note that the high false positive rate for WD is consistent with its high purity because of the small number of sources with $z > 0.8$ in the dataset.

\begin{table}
    \caption[]{Metrics as defined in Appendix \ref{ap:metrics_appendix} for evaluating the target selection. Obtained using the DESI DR1 catalogue with the respective WW and WD magnitude cuts.}
    \label{tab:conf_metrics}
    \centering
    \begin{tabular}{l c c}
        \hline
        \hline
        \noalign{\smallskip}
        Metric & WW  & WD \\
        \noalign{\smallskip}
        \hline
        \noalign{\smallskip}
        Purity & $79.13 \%$ & $94.82 \%$  \\
        Completeness & $98.46 \%$ & $99.64 \%$ \\
        False Positive Rate & $9.88 \%$ & $39.16 \%$\\
        False Negative Rate & $1.54 \%$ & $0.36 \%$\\
        \noalign{\smallskip}
        \hline
    \end{tabular}
\end{table}

\begin{figure}
        \centering
        \includegraphics[width=\linewidth]{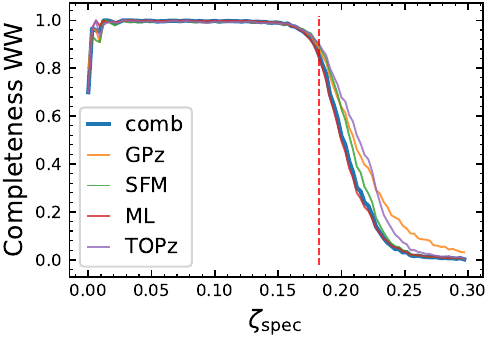}
        \caption{Completeness of WW target selection for the validation sample and for the five models calculated across $\zeta$. The combined model is shown as the thicker blue line, and GPz, SFM, ML, and TOPz models are shown in orange, green, red, and violet thinner lines, respectively.}
        \label{fig:completeness-WW}
\end{figure}

\begin{figure}
        \centering
        \includegraphics[width=\linewidth]{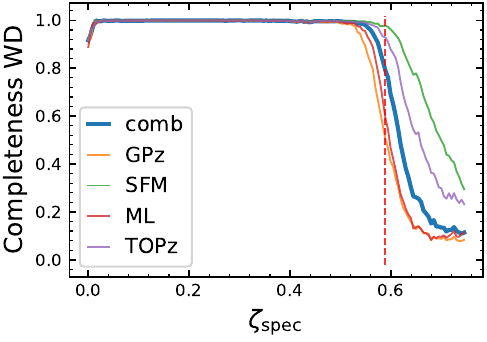}
        \caption{Analogous to Fig. \ref{fig:completeness-WW} but for WD.}
        \label{fig:completeness-WD}
\end{figure}

Figures \ref{fig:completeness-WW} and \ref{fig:completeness-WD} provide the completeness computed across $\zeta_{\mathrm{spec}}$ for all five methods and for WW and WD, respectively. Completeness here is defined as in Eq. \ref{eq:compl_all_data}, but with the count of galaxies fulfilling the target condition within narrow redshift bins. Both plots show the target selection limit with a vertical red dashed line. The completeness lines are low for the nearby galaxies, tend to a high plateau for all models at intermediate redshifts, and decrease progressively closer to the target limits. The first trend can be expected due to the small sample size in the nearby Universe. The intermediate redshift plateau appears because the photo-$z$ uncertainties are too small to "take" the correct targets out of the boundary, located too far to the side. Near the target limit, the completeness decreases due to the uncertainties in photo-$z$ measurements and the presence of outliers.

We note that purity cannot be estimated in redshift ranges, and thus cannot be included in Figures \ref{fig:completeness-WW} and \ref{fig:completeness-WD}, because it is calculated using the whole sample (Eq. \ref{eq:purity}). In other words, purity checks how many sources are correctly determined to be inside the target limit with respect to all target sources. By default, this compares the number of sources outside of the spec-$z$ range with respect to those inside. It could nonetheless be calculated in photo-$z$ bins instead, but this is not done because photo-$z$ values are not used for defining the target condition.

Comparing Fig. \ref{fig:completeness-WD} and the total purity of each model in WD, the completeness of each model increase inversely to the purity. Following the completeness tails of each model around $z=0.8$ ($\zeta_{\mathrm{spec}}$ = 0.588) from left to right (worse completeness at around $\zeta_{\mathrm{lim}}$), the corresponding purity values are the following: GPz = 95.79\%, ML = 95.39\%, Combined = 94.82 \%, TOPz = 89.66\%, and SFM = 87.26\%. Thus, for models with a better purity, the completeness at the target threshold is lower. This can be expected as the more pure the sample, i.e., the more of the selected targets have spec-$z$ inside the threshold, the fewer sources are taken and therefore the less complete the dataset is.


\section{Summary}

In this paper, we have described how the WAVES spectroscopic target selection was done. To generate a redshift-limited selection of targets with optimal completeness down to faint magnitudes is challenging. The desired completeness of 96\% is difficult to achieve with simple colour-based selection. To tackle this challenge, we used four different methods of photometric redshift estimation utilising the 9-band VST+VISTA photometry. The methods included empirical (SFM, GPz, ML) and template-fitting (TOPz) approaches. We combined the PDFs of the four codes through logarithmic pooling, and obtained improved photometric redshifts for the sources in the input photometry catalogue \citep{bellstedt2026wideareavistaextragalactic}. We tested our methods on the already available DESI DR 1 data that was flux limited to the WAVES limit, i.e., $Z$-band magnitude $m_z$ = 21.2. These photo-$z$ results showed consistency between the training and the DESI validation datasets. As seen in Table 1, the $\sigma_{\mathrm{NMAD}}(\Delta \zeta)$ of the combined photo-$z$s in the validation data was $0.0227$, finer than the individual methods. We also showed that the combined photo-$z$ overcame the limitations of the individual methods by reducing the underestimation of the redshift for low redshift or fainter magnitudes.

The combined photo-$z$ was chosen by the WAVES collaboration to define the target catalogue. This was done using the PDF and selecting all sources that have probabilities of $P_{z<0.2}$ = 0.14 and $P_{z<0.8}$ = 0.24 to be within WW and WD target thresholds, respectively. These probability values were chosen to provide a completeness of 96\% in each survey for the training sample. The target selection on the DESI dataset promises a high completeness and purity, specially in WD, although the real purity and completeness obtained will be determined when 4MOST spectra become available.

The compendium of catalogues of photo-$z$s for all WW and WD sources and for all five models will be made public in the form of WAVES RIP (see Appendix \ref{app:RIP-data}), currently available internally to the WAVES team. These catalogues exclusively include photo-$z$ information: PDFs in the form of percentiles, CDF values for a fixed redshift grid, the PDFs peaks and errors, and fitting parameters relevant for each model. With this catalogues, we intend to provide the community with the information on which sources 4MOST will aim to observe and measure their spec-$z$ within WAVES. The photo-$z$s can be used for preliminary science and methodological proofs of concept, helping to design the state-of-the-art science that WAVES will make possible.


\begin{acknowledgements}
This work was funded by the Estonian Ministry of Education and Research (grant TK202), Estonian Research Council (grants PRG3034, MOB3JD1284, PSG1200) and the European Union's Horizon Europe research and innovation programme (EXCOSM, grant No. 101159513). Extensive exploratory analysis in this work was done using the TOPCAT software \citep{2005ASPC..347...29T}. All the figures were generated using the Matplotlib package \citep{Hunter:2007}. The final catalogues used for plotting have been joined and handled with the Astropy package \citep{2013A&A...558A..33A, 2018AJ....156..123A, 2022ApJ...935..167A}. 
GK \& MB are supported by the Polish National Science Center through grant no.\ 2020/38/E/ST9/00395 and by the Polish Minister of Science and Higher Education under the agreement no.\ 2026/WK/06.
JL(oveday) acknowledges support from a Leverhulme International Fellowship.
SP is supported by the Science and Technology Facilities Council (STFC), grant number ST/Y509620/1.

Based on 4MOST observations collected at the European Southern Observatory under ESO programme 116.29EL.001. Funding for the construction of 4MOST, its science operations, and data processing has been provided by the 4MOST Consortium: https://4most.eu/cons. 
WAVES is a joint European-Australian project based around a spectroscopic campaign using the 4-metre Multi-Object Spectroscopic Telescope. The WAVES input catalogue is based on data taken from the European Southern Observatory’s VST and VISTA telescopes (ID 179.A-2004 and ID 177.A-3016). Complementary imaging of the WAVES regions is being obtained by a number of independent survey programmes including GALEX MIS, VST, WISE, Herschel-ATLAS, and ASKAP providing UV to radio coverage. WAVES is funded by the ARC (Australia) and the participating institutions. The WAVES website is https://wavesurvey.org.

This research used data obtained with the Dark Energy Spectroscopic Instrument (DESI). DESI construction and operations is managed by the Lawrence Berkeley National Laboratory. This material is based upon work supported by the U.S. Department of Energy, Office of Science, Office of High-Energy Physics, under Contract No. DE–AC02–05CH11231, and by the National Energy Research Scientific Computing Center, a DOE Office of Science User Facility under the same contract. Additional support for DESI was provided by the U.S. National Science Foundation (NSF), Division of Astronomical Sciences under Contract No. AST-0950945 to the NSF’s National Optical-Infrared Astronomy Research Laboratory; the Science and Technology Facilities Council of the United Kingdom; the Gordon and Betty Moore Foundation; the Heising-Simons Foundation; the French Alternative Energies and Atomic Energy Commission (CEA); the National Council of Humanities, Science and Technology of Mexico (CONAHCYT); the Ministry of Science and Innovation of Spain (MICINN), and by the DESI Member Institutions: www.desi.lbl.gov/collaborating-institutions. The DESI collaboration is honored to be permitted to conduct scientific research on I’oligam Du’ag (Kitt Peak), a mountain with particular significance to the Tohono O’odham Nation. Any opinions, findings, and conclusions or recommendations expressed in this material are those of the author(s) and do not necessarily reflect the views of the U.S. National Science Foundation, the U.S. Department of Energy, or any of the listed funding agencies.

\end{acknowledgements}

\section*{Author Contributions}
\textbf{LES}, \textbf{GK}: Project leaders.\\
\textbf{IB}, \textbf{MB}: Compendium of spec-$z$ catalogues.\\
\textbf{SB}, \textbf{SPD}, \textbf{ASGR}: Creation of photometry catalogues.\\
\textbf{GK}, \textbf{IB}, \textbf{MB}, \textbf{BD}, \textbf{SPD}, \textbf{KJD}, \textbf{WH}, \textbf{DP}, \textbf{LT}, \textbf{TT}, \textbf{ET}: Processing of photo-z models and/or contribution to data products.\\
\textbf{IB}, \textbf{SB}, \textbf{MB}, \textbf{BD}, \textbf{KJD}, \textbf{WH}, \textbf{MJ}, \textbf{ZRJ}, \textbf{JL(aur)}, \textbf{JL(oveday)}, \textbf{SP}, \textbf{ASGR}, \textbf{ENT}, \textbf{TT}, \textbf{ET}: Contribution to the text and/or figures.\\
\textbf{SB}, \textbf{SPD}, \textbf{ASGR}: WAVES leadership.\\
\textbf{JL(oveday)}, \textbf{ASGR}: Formal quality control of photo-z catalogues.\\
\bibliographystyle{aa} 
\bibliography{photoz_references} 

\begin{appendix}

\section{PDF from percentiles}
\label{ap:pdf-from-perct}

The PDFs in the RIP tables are stored in the 101 columns named as \code{zeta\_percentile\_array\_{n}}, with \code{n} between 0 and 100. These values  correspond to the 101 percentile values of the $\zeta_{\mathrm{phot}}$ CDF for a given galaxy. By definition, the percentiles correspond to the values of the CDF defined as \code{np.linspace(0, 1, 101)}, i.e. from 0 to 1 increasingly in each percentile step. As $\mathrm{CDF}(x) = \int \mathrm{PDF}(x')\,dx'$ and thus $\mathrm{PDF}(x) = \Delta \mathrm{CDF}(x) / \Delta x $, the gradient of the $\mathrm{CDF}(\zeta)$ with respect to $\zeta$ provides the PDF, with the caveat of having 101 points to define any PDF shape.

The PDF values (\code{pdf\_values}) can then be obtained from the gradient on the CDF (\code{cdf\_values}) function between percentiles (\code{perc\_values}): 

\code{pdf\_values = np.gradient(cdf\_values, perc\_values)}

The function \code{numpy.gradient}\footnote{\url{https://numpy.org/devdocs/reference/generated/numpy.gradient.html}} that we used for transforming the CDF into PDF in the paper calculates the gradient through central differences of an N-size array. The \code{numpy.gradient} central differences were computed in first order for the 0th and 100th percentile edges, and in second order for the rest. Including the \code{zeta\_percentile\_array\_{n}} gives the x-axis position of each CDF step, indicating the spacing between points to calculate the gradient using the appropriate interval.

\section{Logarithmic Pooling Example}
\label{ap:log-pool}

\begin{figure}[h]
    \centering
    \includegraphics[width=\linewidth]{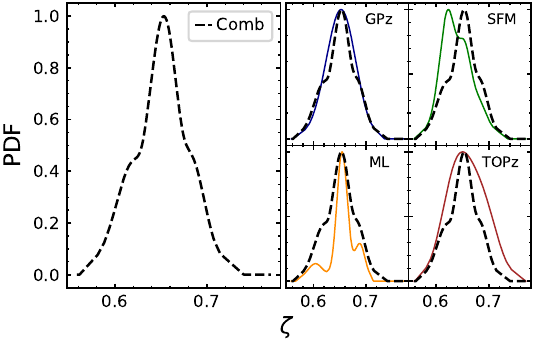}
    \caption{Example of PDFs extracted for a single galaxy for each individual model. The panel on the left shows the combined PDF as a black dashed line, while the 4 panels on the right show each individual PDF alongside the combined one: GPz in the top-left in blue, SFM in the top-right in green, ML in the bottom-left in yellow, and TOPz in the bottom-right in red.}
    \label{fig:pdf-examples}
\end{figure}

Figure \ref{fig:pdf-examples} shows the PDF as a function of $\zeta$ obtained using the steps described in Sect. \ref{subsect:comb-construction}. Given the shape of the individual models, one can develop an intuition of how the logarithmic pooling affects the shape of the combined PDF. The central peak is enhanced by the main peaks of the GPZ, ML and TOPz models, and the wing-bumps on both sides of the peak can be attributed to the main peak of SFM, to the two secondary peaks of the ML model, to the extension of the TOPz peak towards high $\zeta$, and the broad width of the peak in GPZ. It is worth clarifying that this is a PDF with a very simple shape and this is why it was chosen to be shown as an example.

\section{Visualization of the worst-performing bin in Fig. \ref{fig:stats-comb}}
\label{ap:bad_bin}

\begin{figure}[h]
        \centering
        \includegraphics[width=\linewidth]{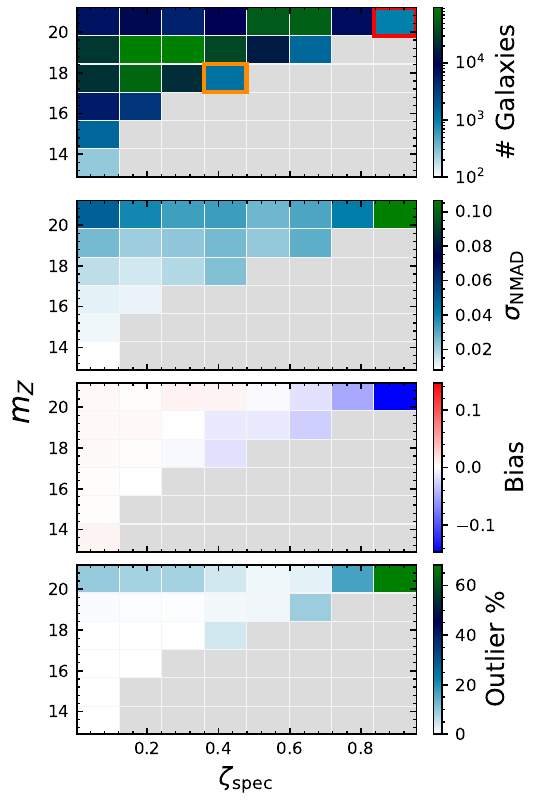}
        \caption{Same as Figure \ref{fig:stats-comb}, but with an additional panel on top of the three original ones, that indicates the number of galaxies in each of the bins in the $\zeta_{\mathrm{spec}}$ versus $m_z$ space. The bin with the largest $\sigma_{\mathrm{NMAD}}$, Bias, and \% of outliers is highlighted by a red rectangle. The comparison bin with a similar numbers of sources is also highlighted by a dark orange rectangle.}
        \label{fig:stats-comb-x4}
\end{figure}

\begin{figure}
        \centering
        \includegraphics[width=\linewidth]{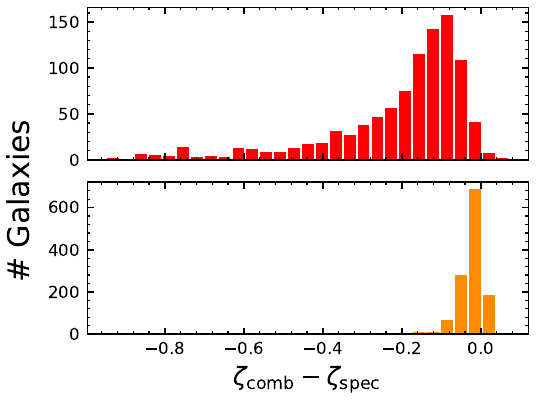}
        \caption{The red (top) and dark orange (bottom) $\zeta_{\mathrm{comb}} - \zeta_{\mathrm{spec}}$ histograms correspond to the rectangles in the upper panel of Fig. \ref{fig:stats-comb-x4}. The binning of the histograms are the same. The top panel shows a long tail towards negative $\zeta_{\mathrm{comm}} - \zeta_{\mathrm{spec}}$, which is missing in the bottom panel.}
        \label{fig:hists_stats-comb}
\end{figure}

Figure \ref{fig:stats-comb-x4} shows the same statistics and the same bins as in Fig. \ref{fig:stats-comb}, but with an additional fourth panel on top showing the number of galaxies in each bin. The worst-performing bin is marked with a red rectangle, and another bin with a similar number of sources is marked with an orange rectangle. The histograms of $\zeta_{\mathrm{comb}} - \zeta_{\mathrm{spec}}$ for both bins are plotted in Fig. \ref{fig:hists_stats-comb}, showing a long tail towards negative $\zeta_{\mathrm{comb}} - \zeta_{\mathrm{spec}}$ that is missing in the dark orange bin. This indicates that $\zeta_{\mathrm{comb}}$ for the majority of the red bin sources has been underestimated. This is due to the low number of training sources in this $\zeta_{\mathrm{spec}}$-$m_z$ region, which makes the photo-$z$ measurements match the more numerous sources with lower spec-$z$. The new 4MOST data will potentially solve this issue as it will provide new sources in the unexplored region of the galaxy population.

\section{Target Selection Performance Metrics}
\label{ap:metrics_appendix}

To evaluate the performance of the target selection method as described in Sec. \ref{sect:target-slect}, the metrics of Purity, Completeness, False Positive Rate, and False Negative Rate are used. $N_\text{total}$ is the total number of galaxies in the validation set, out of which $N_\text{total, $z$\,<\,$z$\_lim}$ and $N_\text{total, $z$\,>\,$z$\_lim}$ are those with redshift within and beyond the survey limit, representing the ideal targets and non-targets, respectively. Of the $N_\text{sel}$ galaxies selected, $N_\text{sel, $z$\,<\,$z$\_lim}$ are those correctly selected within the redshift limit, and $N_\text{sel, $z$\,>\,$z$\_lim}$ are those incorrectly included despite lying beyond it. $N_\text{not sel, $z$\,<\,$z$\_lim}$ denotes the number of ideal targets that the method failed to include in the catalogue. These metrics are formally defined as follows:
\begin{equation}
    \label{eq:purity}
    \text{Purity is } P = 1 - \dfrac{N_\text{sel, $z$\,>\,$z$\_lim}}{N_\text{sel}}\,\,,
\end{equation}
\begin{equation}
    \label{eq:compl_all_data}
    \text{Completeness is } C = \dfrac{N_\text{sel, $z$\,<\,$z$\_lim}}{N_\text{total, $z$\,<\,$z$\_lim}}\,\,,
\end{equation}
\begin{equation}
    \text{False Positive Rate is } FPR = \dfrac{N_\text{sel, $z$\,>\,$z$\_lim}}{N_\text{total, $z$\,>\,$z$\_lim}} \,\,,
\end{equation}
\begin{equation}
    \label{eq:fnr}
    \text{False Negative Rate is } FNR = \dfrac{N_\text{not sel, $z$\,<\,$z$\_lim}}{N_\text{total, $z$\,<\,$z$\_lim}}    \,\,.
\end{equation}

\section{Additional model comparison}
\label{app:comp_plots}
\begin{figure}
        \centering
        \includegraphics[width=\columnwidth]{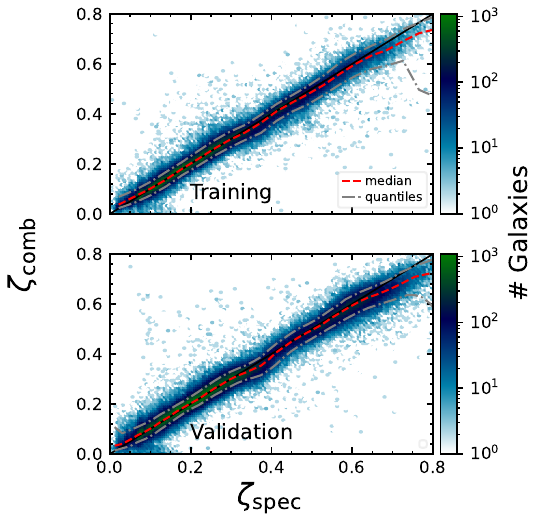}
        \caption{The photometric redshift estimation, $\zeta_{\mathrm{comb}}$ ,
    as a function of spectroscopic redshift $\zeta_{\mathrm{spec}}$. The red dashed line shows the running median, and the grey dot-dashed lines mark the 10th and 90th percentiles in bins of $\zeta_{\mathrm{spec}}$. The upper and lower rows of panels correspond to the training and validation sets, respectively.}
        \label{fig:comb_zetavspec_zeta}
\end{figure}

\begin{figure*}
        \centering
        \includegraphics[width=\linewidth]{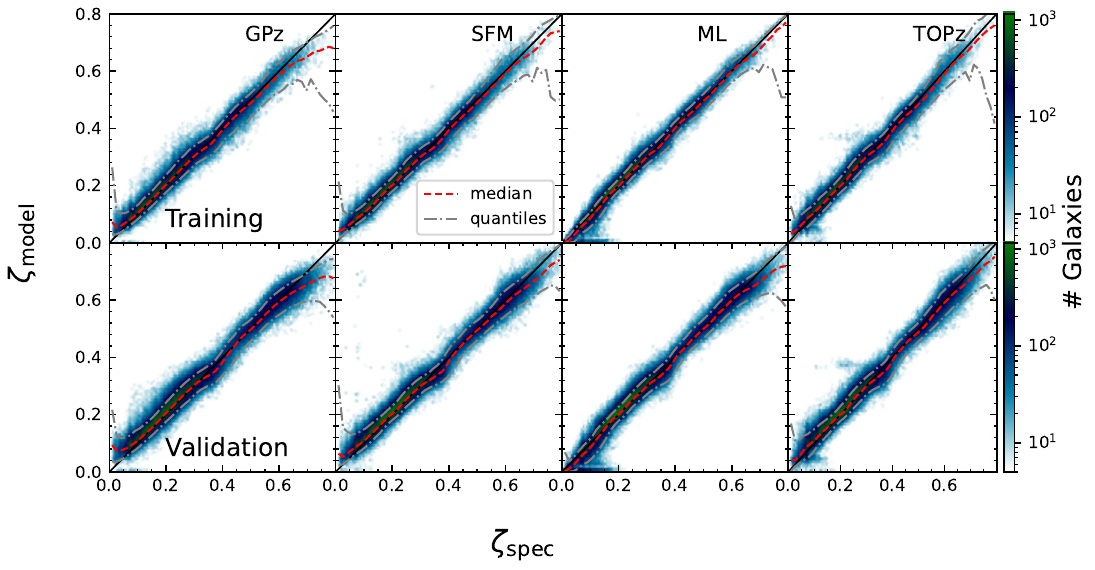}
        \caption{Comparison of photo-$z$ estimates ($\zeta_\text{model}$) of the four models, with spectroscopic redshifts ($\zeta_\text{spec}$) for the sources in the training (upper panels) and validation (lower panels) sets. The red line is the running median and the grey lines are the 10th and 90th percentiles.}
        \label{fig:zeta_model_zeta_spec}
\end{figure*}

The Figures \ref{fig:comb_zetavspec_zeta} and \ref{fig:zeta_model_zeta_spec} are equivalent to Figures \ref{fig:comb_deltazetavspec_zeta} and \ref{fig:delta_eta_model_zeta_spec}, but instead of the residuals $\zeta_{\mathrm{model}}- \zeta_{\mathrm{spec}}$ as function of $\zeta_{\mathrm{spec}}$, here $\zeta_{\mathrm{model}}$ is shown.

\section{WAVES photometric redshift catalogue}
\label{app:RIP-data}

The public release of the photo-$z$ catalogue will be done as the Quality Controlled (QC) Released Information Pack (RIP) \code{photoz\_various\_base}. This is the formally accepted data package that has undergone an internal reviewing through a QC process within the WAVES team, prior to become available the WAVES database. The RIP is currently available internally for the WAVES team. The files are in \code{.parquet} format and include an extensive header description that was created in \code{.maml}\footnote{\url{https://github.com/asgr/MAML-Format}} format and attached to the \code{.parquet} files. This includes the columns descriptions and relevant information related to the data creation like references, contact information, or related datasets. The directory also includes a markdown \code{.md} file with an exhaustive description of its content. The validation of the data directory was done using \code{valrip}\footnote{\url{https://github.com/TrystanScottLambert/valrip}}.

The sources available are those from the WAVES photometric catalogue RIP \code{photometry\_profound\_base\_v1} \citep{bellstedt2026wideareavistaextragalactic}. All five photo-$z$ models were applied to these sources and the main results are included in the files. The only columns available both in the photo-$z$ and photometry RIPs are the (ra, dec) coordinates and the uberIDs, the WAVES internal identification labels. Among the multiple columns available, a set of 101 percentiles in the $\zeta$ space are included. This can be used to recover the source's PDF as described in Appendix \ref{ap:pdf-from-perct}.

Figure \ref{fig:photoz-hist} shows the histogram of the photo-$z$ result \code{zeta\_best} ($\zeta_{\mathrm{photo}}$ here) of the sources in the dataset. It is calculated as the weighted posterior using the highest (best) peak in the PDF. The histogram in blue shows the distribution across the whole photo-$z$ RIP, and the histogram in red shows the sources labelled as galaxies after matching with the WAVES star/galaxy separation catalogue, the \code{stargalsep\_various\_base} RIP currently in preparation. The sharp rise in source counts near $\zeta = 1.4$ ($z \simeq 3.05$) corresponds to the redshift upper limit of the models. Sources accumulate there because their redshift estimates cannot exceed it.

We advise the reader and potential user of the catalogue to make sure to combine multiple WAVES RIPs in order to make an adequate use of this catalogue. The WAVES photometric redshift is currently available internally to the WAVES team members, and it will be made available to the public in the first WAVES data release.

\begin{figure}
        \centering
        \includegraphics[width=\linewidth]{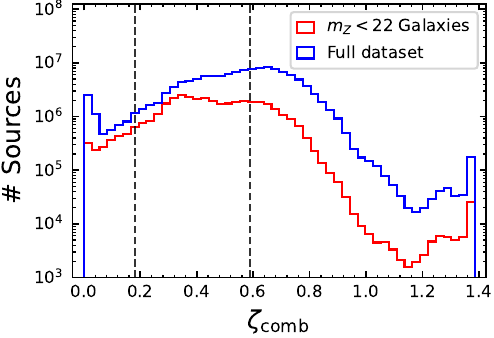}
        \caption{Histogram for the $\zeta_{\mathrm{comb}}$ of all the \code{photometry\_profound\_base/v1} RIP sources in blue, and those corresponding to galaxies using the RIPs star-galaxy separation labels, in red. The black dashed vertical lines indicate the WW and WD thresholds.}
        \label{fig:photoz-hist}
\end{figure}

\section{Detailed PIT}
\label{app:PIT-all}

\begin{figure}
        \centering
        \includegraphics[width=\linewidth]{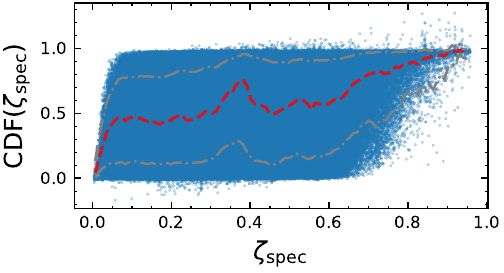}
        \caption{Scatter plot of the CDF$(\zeta_{\mathrm{spec}})$ of each validation galaxy across $\zeta_{\mathrm{spec}}$. The red dashed line indicated the median of the CDF$(\zeta_{\mathrm{spec}})$ , and the gray dash-dot lines its 10 and 90 percentiles.}
        \label{fig:PIT-all}
\end{figure}

Figure \ref{fig:PIT-all} provides the PIT as a scatter plot of the CDF$(\zeta_{\mathrm{spec}})$ values with respect to $\zeta_{\mathrm{spec}}$, for all the galaxies in the validation sample and for the combined photo-$z$s. The CDF values that are outside of the [0, 1] range arise because of the PDF being obtained through the percentiles: if a galaxy's $\zeta_{\mathrm{spec}}$ is outside of the percentile range, the CDF is extrapolated out of the [0, 1] range. This is also the case for Fig. \ref{fig:pit-3mags}, but as Fig. \ref{fig:PIT-all} shows, the amount of "out of range sources" is small and thus have a negligible effect on the PIT shape.

\section{Photometry of G09 field}
\label{app:G09-photometry}

\begin{figure*}
        \centering
        \includegraphics[width=\linewidth]{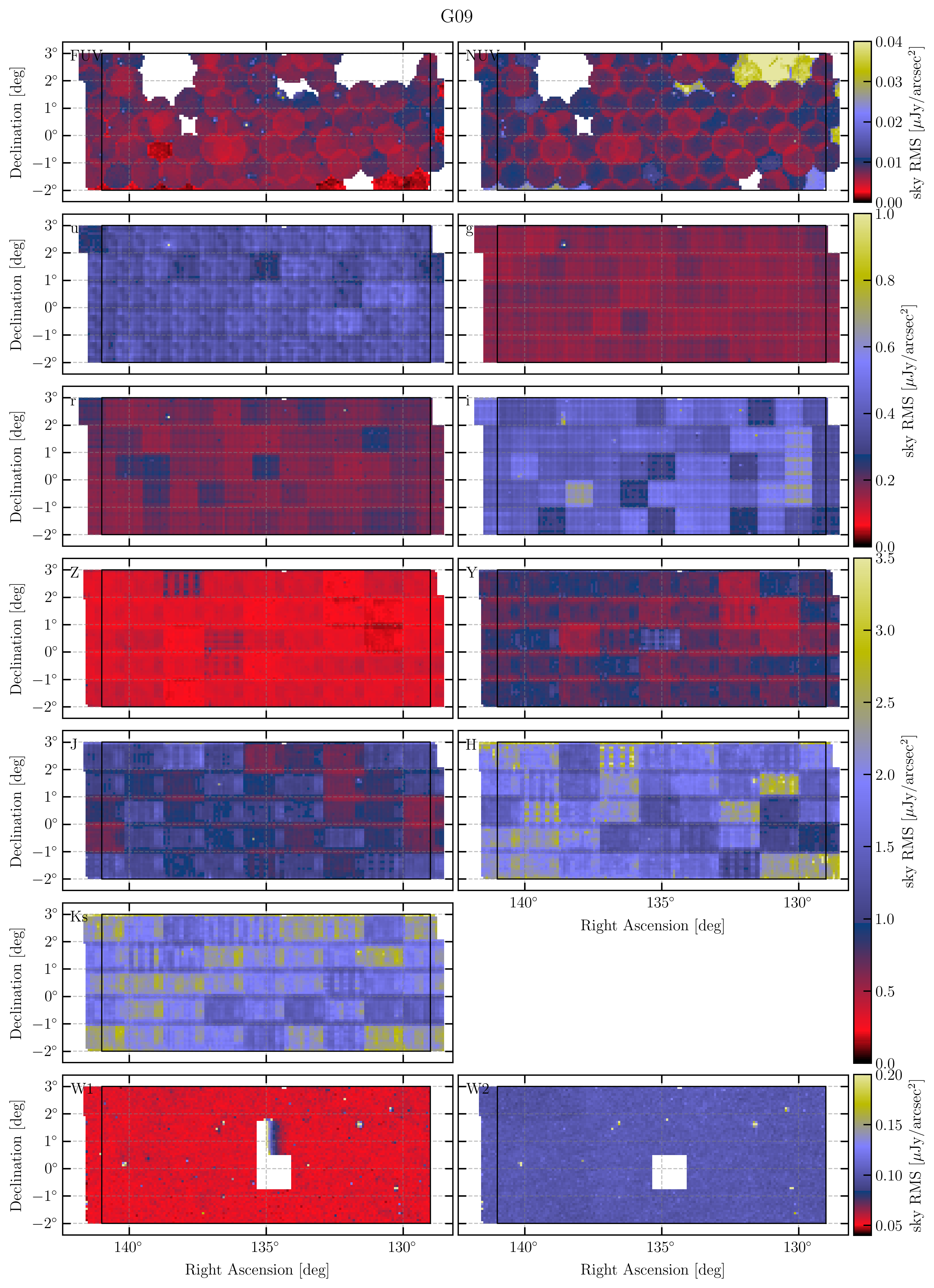}
        \caption{Coverage of the G09 region in the $FUV$, $NUV$, $u$, $g$, $r$, $i$, $Z$, $Y$, $J$, $H$, $K_S$, $W1$, and $W2$ bands, generated using \texttt{PROPANE} \citep{2024MNRAS.528.5046R} and showing the skyRMS values computed with \code{ProFound} \citep{2018MNRAS.476.3137R}} 
        \label{fig:G09-coverage}
\end{figure*}

Fig. \ref{fig:G09-coverage} shows the $FUV$-$W2$ coverage in the G09 region, as derived in the same way as \cite{bellstedt2026wideareavistaextragalactic}. While only $u$-$K_s$ bands were used in the photo-z calibration in this work, the full photometry has been extracted for consistency with the full WAVES photometry, and the G09 photometry is included as part of the \code{photometry\_profound\_base} RIP.

\end{appendix}

\end{document}